\documentclass[a4paper,11pt]{article}

\usepackage[small,bf,hang]{caption} 

\usepackage[ruled,linesnumbered]{algorithm2e}
\usepackage{amsmath,amsthm,amssymb}
\usepackage{graphicx,subcaption,tikz}
\usepackage{comment,xspace,paralist}							
\usepackage[shortlabels]{enumitem}
\setlist[itemize]{itemsep=2pt,parsep=0pt,topsep=4pt,partopsep=0pt}
\setlist[enumerate]{label=\upshape(\alph*),itemsep=2pt,parsep=0pt,topsep=4pt,partopsep=0pt}	
\usepackage{hyperref}
\usepackage{changepage}
\hypersetup{
    colorlinks=true,
    citecolor = blue,
    linkcolor=blue,
    filecolor=magenta,
    urlcolor=cyan,
}
\usepackage[margin=1in]{geometry}
\usepackage{verbatim}
\usepackage[capitalize]{cleveref}
\usepackage{color}
\usepackage{authblk}

\usetikzlibrary{decorations.pathreplacing, calligraphy}

\definecolor{ptInk}{HTML}{1D2A36}
\definecolor{ptTeal}{HTML}{14665F}
\definecolor{ptSlate}{HTML}{385B80}
\definecolor{ptRust}{HTML}{88451F}
\tikzset{
    pt diagram/.style={
        x=.07\linewidth, y=1cm, font=\small, text=ptInk,
        line cap=round, line join=round, inner sep=1.2pt
    },
    pt set/.style={draw=ptTeal, fill=ptTeal!5, line width=.62pt},
    pt dashed/.style={draw=ptSlate, dash pattern=on 3pt off 2pt, line width=.7pt},
    pt inner/.style={draw=ptTeal, fill=ptTeal!12, line width=.55pt},
    pt edge/.style={draw=ptInk, line width=.85pt},
    pt vertex/.style={circle, fill=ptInk, inner sep=0pt, minimum size=4.6pt},
    pt top/.style={draw=ptRust, line width=.58pt, rounded corners=1.8pt},
    pt bottom/.style={draw=ptSlate, line width=.58pt, rounded corners=1.8pt},
    pt block/.style={draw=ptInk, line width=.55pt, rounded corners=2.2pt}
}

\newtheorem{theorem}{Theorem}[section]
\newtheorem{lemma}[theorem]{Lemma}

\Crefname{claim}{Claim}{Claims}

\Crefname{subsection}{Subsection}{Subsections}

\Crefname{conjecture}{Conjecture}{Conjectures}
\theoremstyle{definition}

\expandafter\let\expandafter\oldproof\csname\string\proof\endcsname
\let\oldendproof\endproof
\renewenvironment{proof}[1][\proofname]{%
	\oldproof[\normalfont\bfseries #1]%
}{\oldendproof}
\usepackage[T1]{fontenc}

\newcommand{\cyc}{\mathcal{C}}
\newtheorem{proposition}[theorem]{Proposition}

\usepackage{libertinus}

    \title{List 3-coloring graphs with no induced path on nine vertices}
    
    \author[1]{Shenwei Huang}

    \author[2]{Yidong Zhou}

	\affil[1] {School of Mathematical Sciences and LPMC, Nankai University, Tianjin 300071, P.R.~China. Email: {\tt shenweihuang@nankai.edu.cn}.}

    \affil[2] {College of Computer Science, Nankai University, Tianjin 300350, China.}

\begin{document}

\maketitle

\begin{abstract}
    We give a deterministic polynomial-time algorithm that decides whether a graph with no induced path on nine vertices admits a proper coloring from prescribed subsets of three colors.
    The algorithm constructs such a coloring whenever one exists.
    In particular, ordinary $3$-coloring is polynomial-time solvable on $P_9$-free graphs.

\medskip

\end{abstract}

\section{Introduction}\label{sec:intro}

    All graphs are finite and simple.
    We denote the path and the cycle on $t$ vertices by $P_t$ and $C_t$, respectively.
    A graph is $H$-free if it has no induced subgraph isomorphic to $H$.
    A list assignment $L$ gives each vertex $v$ a set $L(v)\subseteq\{0,1,2\}$.
    An $L$-coloring of a graph $G$ is a proper coloring $f$ of $G$ with $f(v)\in L(v)$ for each vertex $v$.

    Bonomo et al.~\cite[Theorem~1]{BCMS} gave a polynomial-time algorithm for list $3$-coloring $P_7$-free graphs.
    For every fixed $t$, Pilipczuk, Pilipczuk and Rz\k{a}\.zewski~\cite[Section~3.1]{PPR} gave an $n^{O(\log^2 n)}$-time algorithm for list $3$-coloring $n$-vertex $P_t$-free graphs.
    Hajebi, Li and Spirkl~\cite[Abstract]{HLS} listed the complexity of ordinary $3$-coloring on $P_8$-free graphs as an open problem.
    We prove the following theorem, which also applies to $P_8$-free graphs since every induced $P_9$ contains an induced $P_8$.

    \begin{theorem}\label{thm:main}
        There is a deterministic polynomial-time algorithm that, given a $P_9$-free graph $G$ and a list assignment $L$, returns an $L$-coloring of $G$ or determines that none exists.
    \end{theorem}

    Taking $L(v)=\{0,1,2\}$ for every vertex gives the ordinary $3$-coloring algorithm.
    We use lists because fixing the colors of a separator leaves independent list problems on the remaining components.

    A triangle need not admit a long induced path from an outside vertex.
    For example, if a vertex has just one neighbor in a triangle, an induced path from that vertex into the triangle has length at most two.
    We instead count certain connected induced subgraphs on at most nine vertices, called cores.
    They include induced cycles of lengths five, seven and nine and certain graphs containing triangles.
    Each core has an expansion that may contain arbitrarily many vertices.
    A coloring of the core determines the colors of the whole expansion whenever it extends.
    In addition, every vertex outside the expansion that sees it starts an induced three-edge path into it.
    We use these paths to control how a vertex can meet several pairwise anticomplete expansions.
    We use the color constraint to decrease a bounded weight on each core whose expansion receives a prescribed color.

    Section~\ref{sec:cores} reduces the case with no core to bipartite graphs, and Section~\ref{sec:bip} solves the bipartite list problem.
    For the recursive step we distinguish two cases according to the number of pairs of expansions that touch.
    If few pairs touch, we obtain a separator by counting contacts in distance layers and use common neighbors to prescribe colors in Sections~\ref{sec:sep} and~\ref{sec:sparse}.
    If many pairs touch, we select bounded sets in the expansions in Section~\ref{sec:exposure} and analyze adjacencies between them in Section~\ref{sec:matrices}.
    Section~\ref{sec:algorithm} proves that each step decreases a weighted count of cores by a fixed proportion in every remaining component.
    Sections~\ref{sec:limit} and~\ref{sec:pt-obstruction} give separate obstructions to extending the sparse and dense arguments to $P_{10}$-free graphs.

    We identify an induced subgraph with its vertex set when convenient.
    We write $G[X]$ for the graph induced by $X$, $G-X$ for $G[V(G)\setminus X]$, and $N(v)$ for the open neighborhood of $v$.
    We put $N[v]=N(v)\cup\{v\}$ and indicate the graph by a subscript when necessary.
    A stable set is a set of pairwise nonadjacent vertices.
    A vertex \emph{sees} a set if it has a neighbor in it, and sees a vertex if it is adjacent to it.
    We say that it \emph{misses} a set or a vertex if it does not see it.
    Two sets \emph{touch} if they intersect or some edge joins them.
    They are \emph{anticomplete} if they do not touch, and \emph{complete to one another} if they are disjoint and all edges between them are present.
    The length of a path is its number of edges.
    We use the fact that every induced path of length at least eight contains an induced $P_9$.

    A \emph{prescription} is a map from a subset of $V(G)$ to $\{0,1,2\}$.
    A coloring agrees with it if their values coincide on its domain.
    When processing a prescription we discard it if it violates a list or an edge.
    Otherwise we delete the prescribed vertices and remove their colors from the lists of their neighbors.
    We repeat this operation on singleton lists, rejecting if an empty list occurs.
    We call this operation \emph{propagation}.
    Every coloring of the remaining instance extends by restoring the fixed colors.
    Conversely, every original coloring agreeing with the prescription restricts to a coloring of the remaining instance.
    A family of prescriptions \emph{covers} an instance if every $L$-coloring agrees with at least one of them.

\section{Connected sets admitting three-edge extensions}\label{sec:cores}

    Let $G$ be a $P_9$-free graph with lists $L(v)\subseteq\{0,1,2\}$.
    We may reject the instance if $G[N(v)]$ is not bipartite for some $v$, since every neighbor of $v$ must receive one of the two colors other than the color of $v$.
    Throughout the structural arguments we therefore assume that all open neighborhoods induce bipartite graphs.
    In particular, $G$ is $K_4$-free.

    Call a set $H\subseteq V(G)$ a \emph{core} if $G[H]$ is connected and nonbipartite, $|H|\le9$, and the following condition holds.
    For every nonempty stable set $U\subseteq H$, there is an induced path $a,b,c$ in $G[H]$ with $a\in U$ and $b,c\notin U$.
    Equivalently, some $a\in U$ has both a neighbor and a nonneighbor in one component of $G[H\setminus U]$.
    Indeed, on a path in that component from a neighbor of $a$ to a nonneighbor, the first consecutive pair where adjacency changes yields $b,c$.
    All cores can be enumerated in polynomial time by testing vertex sets of bounded size.
    Whether a given set is a core depends only on its induced subgraph.

    For a core $H$, define its \emph{expansion} by $A(H)=H\cup\bigcup_{uv\in E(G[H])}(N(u)\cap N(v))$.
    The graph $G[A(H)]$ is connected because every added vertex sees $H$.
    In any proper $3$-coloring, a vertex added through an edge $uv$ must receive the unique color different from the colors of $u$ and $v$.
    We first show that enlarging the core in this way guarantees a long enough induced path from every vertex that sees it.

    \begin{lemma}\label{lem:expanded-core}
        Suppose that every open neighborhood of $G$ induces a bipartite graph.
        For every core $H$ and every vertex $x\notin A(H)$ with a neighbor in $A(H)$, there is an induced path $x,a,b,c$ with $a,b,c\in A(H)$.
    \end{lemma}
    \begin{proof}
        If $x$ has a neighbor in $H$, then $N(x)\cap H$ is a nonempty stable set by the definition of $A(H)$, so the core condition gives the path.
        Otherwise take a neighbor $a\in A(H)\setminus H$ of $x$.
        By definition $a$ has a neighbor in $H$, and $a$ cannot be complete to $H$ since $G[N(a)]$ is bipartite.
        Connectedness gives adjacent vertices $b,c\in H$ with $a$ adjacent to $b$ and nonadjacent to $c$.
        Since $x$ misses $H$, this gives the required path.
    \end{proof}

    Every induced $C_5$, $C_7$ or $C_9$ is a core.
    In fact, deleting a nonempty stable set from any of these cycles leaves at least one component containing an edge, since the cycle is not bipartite.
    The vertex immediately preceding this component in cyclic order and the first two vertices of the component form the required induced path.

    We now describe what remains when there is no core.
    Form the graph whose vertices are the triangles of $G$, joining two whenever they share an edge.
    For a component $\mathcal T$ of this graph write $R=\bigcup_{T\in\mathcal T}T$.
    Distinct components may yield intersecting vertex sets, so we retain the association with $\mathcal T$.
    Color one triangle of $\mathcal T$ with three distinct colors and propagate across shared edges.
    Every new third vertex is forced, and any conflict or monochromatic edge of $G[R]$ certifies that $G$ has no proper $3$-coloring.
    If no conflict occurs, we obtain three stable sets $S_1,S_2,S_3$ partitioning $R$.
    Every proper $3$-coloring of $G[R]$ has these same color classes, up to permutation.
    This computation is made without the lists.

    \begin{lemma}\label{lem:rigid-triangle-component}
        Suppose that $G$ contains no core.
        For each component $\mathcal T$ for which the preceding coloring succeeds, some color class $S$ is complete to $B=R\setminus S$, and $B$ is anticomplete to $V(G)\setminus R$.
        Moreover, $G[B]$ is connected and bipartite, and every edge of $G[R]$ belongs to a triangle in $\mathcal T$.
    \end{lemma}
    \begin{proof}
        For any $i$, the graph $G[R\setminus S_i]$ is connected and bipartite.
        Indeed, each triangle of $\mathcal T$ retains an edge, any two triangles sharing an edge retain a common vertex, and these retained edges cover $R\setminus S_i$.
        If $S_i$ is complete to $R\setminus S_i$, every edge joining $S_i$ to $R\setminus S_i$ belongs to a triangle in $\mathcal T$.
        To see this, for $b\in R\setminus S_i$ take a triangle of $\mathcal T$ containing $b$ and let $b'$ be its other vertex outside $S_i$.
        For every $s\in S_i$ the triangle $sbb'$ shares the edge $bb'$ with the chosen triangle, so it too belongs to $\mathcal T$.
        Now any edge inside $R\setminus S_i$ forms a triangle with $s$ sharing one of these edges, proving the assertion about all edges.

        We show that the three classes can be distinguished locally around a triangle.
        Fix $T=\{t_1,t_2,t_3\}\in\mathcal T$, indexed so that $t_i\in S_i$.
        For $i\in\{1,2,3\}$ let $A_i(T)$ be the set of common neighbors of the two vertices of $T\setminus\{t_i\}$, including $t_i$ itself.
        This set is contained in $S_i$, since each of its members belongs to a triangle sharing an edge with $T$.
        Put $A(T)=\bigcup_i A_i(T)$.
        Say that $T$ has a \emph{defect of type $i$} if one of the following holds, where $\{i,j,k\}=\{1,2,3\}$.
        \begin{enumerate}
            \item There are nonadjacent vertices $a\in A_j(T)$ and $b\in A_k(T)$.
            \item Some vertex outside $T$ has $t_i$ as its unique neighbor on $T$.
            \item Some vertex anticomplete to $T$ has a neighbor in $A_i(T)$.
        \end{enumerate}
        For the first kind take $a,b$ as witnesses, and for the second take the vertex outside $T$.
        For the third kind take both the vertex missing $T$ and its specified neighbor in $A_i(T)$.

        If some $T$ has no defect, then $G[A(T)]$ is complete tripartite with parts $A_i(T)$.
        Any vertex outside $A(T)$ sees at most one vertex of $T$.
        If it sees $A(T)$, it therefore witnesses a defect of the second or third kind.
        Hence $A(T)$ has no neighbor outside it, so $R=A(T)$ by connectedness of $G[R]$ and $A(T)\subseteq R$.
        Any of its three classes now satisfies the required conditions.

        Suppose every triangle of $\mathcal T$ has a defect.
        Let $T,T'\in\mathcal T$ be equal or share an edge, and select one defect of each.
        Let $H$ consist of $T\cup T'$ together with the witnesses of the two selected defects.
        Then $|H|\le 4+2+2=8$ and $G[H]$ is connected and contains a triangle.
        Since $H$ is not a core, there is a nonempty stable set $U\subseteq H$ such that each vertex of $U$ is complete or anticomplete to every component of $G[H\setminus U]$.
        Every triangle in $H$ meets $U$ exactly once.
        Indeed, if some triangle missed $U$, the component containing that triangle would have a neighbor in $U$ by connectedness.
        Such a neighbor would be complete to the triangle, contrary to $K_4$-freeness.

        Write $U\cap T=\{t_i\}$, and let $C$ be the component of $G[H\setminus U]$ containing $T\setminus\{t_i\}$.
        The set $A_i(T)\cap H$ is contained in $U$ because each of its members forms a triangle with $T\setminus\{t_i\}$.
        Each of its members is complete to $C$.
        Every vertex of $(A(T)\setminus A_i(T))\cap H$ is adjacent to $t_i$ and to a vertex of $T\setminus\{t_i\}$ and so belongs to $C$.
        It follows that a selected defect of the first kind must have type $i$.
        If a vertex of $H$ sees only $t_j$ on $T$ with $j\ne i$, it must belong to $U$, since otherwise it belongs to $C$ and must see $t_i$.
        But in $U$ it must be complete to $C$ and would see both vertices of $T\setminus\{t_i\}$, a contradiction.
        Finally, a vertex of $H$ anticomplete to $T$ cannot see a vertex of $C$, since it would then either lie in $C$ and see $t_i$ or belong to $U$ and be complete to $C$.
        Thus the selected defect of $T$ has type $i$ in every case.

        The same argument with $T'$ as the reference triangle shows that its selected defect has the index of its vertex in $U$.
        These two indices coincide.
        Indeed, if $U$ meets the shared edge, the same vertex is selected, and otherwise the two selected vertices have the same color class because the opposite edge is shared.
        Taking $T=T'$ first shows that each triangle has defects of just one type.
        Connectivity of $\mathcal T$ then shows that all these types have a common index $i$.

        We claim that $S_i$ is complete to $R\setminus S_i$.
        For $a\in S_i$, start with a triangle $T$ containing $a$, so that $a\in A_i(T)$.
        This membership persists when we pass from $T$ to a triangle $T'$ sharing an edge with $T$.
        If the new vertex of $T'$ has index $i$, then $A_i(T)=A_i(T')$.
        Otherwise the new vertex has some index $j\ne i$ and lies in $A_j(T)$.
        It is adjacent to $a$, since a nonedge between $A_i(T)$ and $A_j(T)$ would give a defect whose type is different from $i$.
        Hence $a\in A_i(T')$ in this case as well.
        By connectivity, $a$ sees the two vertices outside $S_i$ of every triangle in $\mathcal T$, proving the claim.

        If $x\notin R$ had a neighbor in $R\setminus S_i$, choose a triangle of $\mathcal T$ containing that neighbor.
        The vertex $x$ has just one neighbor on this triangle, since two would put $x$ in $R$.
        This gives a defect of type different from $i$, a contradiction.
        Thus $S=S_i$ has the required properties.
    \end{proof}

    The next lemma treats overlapping triangle components simultaneously.
    This is needed because identifying vertices one component at a time might create new triangles.

    \begin{lemma}\label{lem:core-free-terminal}
        A core-free $P_9$-free list $3$-coloring instance can be reduced in polynomial time to a bipartite $P_9$-free list $3$-coloring instance, unless infeasibility is certified directly.
        Every coloring of the resulting instance can be extended in polynomial time.
    \end{lemma}
    \begin{proof}
        Apply the preceding coloring procedure to each triangle component, rejecting in case of a conflict.
        Index the resulting sets by $j$, writing $R_j=S_j\cup B_j$ as in Lemma~\ref{lem:rigid-triangle-component}.
        Every triangle contained in $R_j$ belongs to the corresponding triangle component, since each of its edges belongs to a triangle of that component.
        If a triangle meets $B_j$, all its vertices lie in $R_j$ because $B_j$ has no neighbors outside $R_j$.
        Consequently $B_j\cap R_k=\varnothing$ and $R_j\cap R_k\subseteq S_j\cap S_k$ whenever $j\ne k$.
        Moreover, $B_j$ is anticomplete to $R_k\setminus R_j$.

        Take the components of the intersection graph of the sets $R_j$.
        For each such component $I$ put $D_I=\bigcup_{j\in I}R_j$ and $X_I=\bigcup_{j\in I}S_j$.
        In every proper $3$-coloring, $X_I$ is monochromatic, since each $S_j$ is monochromatic and intersections occur only on these sets.
        If $X_I$ contains an edge, reject.
        Here and below, the set $S_j$ can be found by testing its three color classes against the two conditions in Lemma~\ref{lem:rigid-triangle-component}.
        Give $D_I$ the list of those colors $a$ for which each $R_j$, $j\in I$, admits an $L$-coloring giving $S_j$ color $a$.
        This can be tested by the six permutations of the color classes of $R_j$.
        Such choices combine independently because the $B_j$ are private to their respective sets and $X_I$ is stable.

        Contract each connected set $D_I$ to one vertex with this list, leaving all other vertices and lists unchanged, and denote the resulting simple graph by $G'$.
        Every edge leaving $D_I$ has its endpoint in $X_I$.
        Thus every $L$-coloring induces a list coloring of $G'$, and any list coloring of $G'$ extends by the stored choices on the sets $R_j$.
        The contracted graph is $P_9$-free.
        Otherwise the union of the nine sets corresponding to an induced $P_9$ in $G'$ would be connected, and edges could join distinct sets only at consecutive positions.
        A shortest path between the end sets in this union would then be induced and have length at least eight, contradicting the hypothesis on $G$.

        For each $j$ keep one vertex $b_j\in B_j$ and delete $B_j\setminus\{b_j\}$ from $G$.
        Call the resulting induced subgraph $F$.
        Every triangle of $G$ has two vertices in its respective $B_j$, so $F$ is triangle-free.
        If $F$ contained an odd cycle, a shortest such cycle would be induced and have length five, seven or nine by $P_9$-freeness.
        This would be a core, a contradiction.
        Hence $F$ is bipartite.
        In any proper two-coloring of $F$, each $S_j$ is monochromatic because $b_j$ is complete to it, and therefore each $X_I$ is monochromatic.
        All edges between distinct contracted parts remain in $F$, so this two-coloring induces a two-coloring of $G'$.
    \end{proof}

\section{The bipartite case}\label{sec:bip}

    D\'{\i}az et al.~\cite[Section~1]{DYS} identified the complexity of list $3$-coloring on $P_8$-free bipartite graphs as an open problem.
    We give an algorithm on the larger class of bipartite $P_9$-free graphs, which will be used when no core remains.
    Two steps of the algorithm apply without a bound on the length of an induced path.

    First suppose that every list has size at most two.
    An empty list makes the instance infeasible.
    For each vertex with a two-element list use a Boolean variable to indicate which color is chosen.
    For a singleton list the choice is fixed.
    For each edge $uv$ and every color $a$ common to the two lists, impose the clause $(f(u)\ne a)\lor(f(v)\ne a)$, simplifying fixed literals.
    This formula has a satisfying assignment exactly when the lists admit a proper coloring.

    For completeness, after simplifying constants, reject any empty clause and duplicate the literal in each unit clause.
    For each clause $p\lor q$ add the implications $\neg p\to q$ and $\neg q\to p$ on the set of literals.
    Reject if a literal and its negation belong to the same strongly connected component, since each then implies the other.
    Otherwise contract the strongly connected components.
    The resulting graph is acyclic, so order its vertices topologically with edges directed forward.
    Make a literal true if its component comes later than that of its negation.
    If a clause $p\lor q$ were false, writing $t$ for the component index would give $t(p)<t(\neg p)\le t(q)<t(\neg q)\le t(p)$.
    Thus the assignment satisfies the formula.
    We refer to this polynomial-time procedure as the $2$-SAT test.

    Identify the colors with $\mathbb Z_3$.
    For a proper coloring $f$, give an oriented edge $uv$ the unique sign in $\{-1,1\}$ congruent to $f(v)-f(u)$ modulo three.
    The sum of these signs along a walk is its \emph{signed sum}.
    Reversing the orientation negates this sum.

    The next lemma tests whether a coloring can be represented by integer heights on the vertices.

    \begin{lemma}\label{lem:height}
        Given a bipartite graph $G$ and lists $L(v)\subseteq\{0,1,2\}$, one can find in polynomial time an $L$-coloring with signed sum zero on every induced cycle or determine that none exists.
    \end{lemma}
    \begin{proof}
        We treat the components separately, so suppose that $G$ is connected and has $n$ vertices.
        Consider an $L$-coloring $f$ with signed sum zero on every induced cycle.
        Splitting a cycle along a chord expresses its signed sum as the sum of those of two shorter cycles, since the two traversals of the chord cancel.
        Consequently every cycle has signed sum zero in such a coloring.
        By splitting closed walks at repeated vertices and cancelling immediate reversals, the same holds for all closed walks.
        Fix a vertex $z$ and put $h(z)=f(z)$, taking the representative in $\{0,1,2\}$.
        For each $v$, add to $h(z)$ the signs along any path from $z$ to $v$ and denote the result by $h(v)$.
        The closed walk obtained by following one path and returning along another has signed sum zero, so $h(v)$ is well defined.
        For each oriented edge $uv$, the difference $h(v)-h(u)$ equals its sign, and $h(v)\equiv f(v)\pmod3$ for every $v$.
        Conversely, if $h(v)\bmod 3\in L(v)$ at each vertex and $|h(u)-h(v)|=1$ on each edge $uv$, then the residues form an $L$-coloring.
        Its signs are the height differences, which sum to zero on every cycle.

        We try each $h(z)\in L(z)$.
        For each vertex $v$ put $d(v)=\operatorname{dist}(z,v)$.
        Allow at $v$ the integers $a$ with $|a-h(z)|\le d(v)$, $a\equiv h(z)+d(v)\pmod2$, and $a\bmod3\in L(v)$.
        These restrictions are necessary by adding the signs along a shortest path, and at $z$ they fix the chosen value.
        Repeatedly delete a value at a vertex whenever some neighbor has no remaining value differing from it by one.
        No feasible height assignment is lost.
        If a domain becomes empty, discard this choice at $z$.
        Otherwise, when no further deletion is possible, choose the minimum of each domain.
        On an edge $uv$, the minimum at $u$ has a supporting value at $v$, so the minimum at $v$ is at most one more than that at $u$.
        Interchanging $u$ and $v$ gives the same bound in the other direction.
        Since $G$ is bipartite, $d(u)$ and $d(v)$ have opposite parities, so the two minima differ by exactly one.
        Thus the minima give the required heights and their residues give an $L$-coloring.
        There are $O(n^2)$ values in total, and each scan either deletes a value or ends the procedure, so the test takes polynomial time.
    \end{proof}

    We use the $2$-SAT test and the height test of Lemma~\ref{lem:height}.
    Fixing a cycle of nonzero signed sum leaves a set of vertices with lists of size at most two around the cycle.
    We show how to express the conditions imposed on these vertices by each remaining component as clauses of size at most two.

    Let $\mathcal P=\{0,1,2\}$.
    We first describe two operations used in constructing the clauses.
    Suppose that $K$ is bipartite with parts $A,B$ and that a nonempty set $D\subseteq\mathcal P$ of colors is forbidden on all of $A$.
    Delete $D$ from the lists on $A$.
    Every vertex of $B$ still having list $\mathcal P$ may be given the same fixed color of $D$, since $B$ is stable and all its neighbors avoid this color.
    Thus the $2$-SAT test decides feasibility and finds a coloring when one exists.
    The same test works if additional colors are forbidden throughout $B$, since the lists on $B$ then also have size at most two.

    Now let $T$ be a nonempty set of vertices whose lists are contained in a common two-element set.
    Write $f(T)=\{f(v):v\in T\}$.
    For each nonempty subset $D$ of this pair, we can forbid $D\subseteq f(T)$ by clauses of size at most two.
    For $D=\{a\}$ use $f(u)\ne a$ for all $u\in T$.
    For $D=\{a,b\}$ use $(f(u)\ne a)\lor(f(v)\ne b)$ for all ordered pairs of distinct vertices $u,v\in T$.
    In particular, if the vertices of $T$ are complete to $A$ and miss $B$, and these are the only edges from $K$ to vertices whose colors have yet to be chosen, we can eliminate $K$.
    For each $D$ for which $K$ cannot be colored with $D$ forbidden on $A$, forbid $D\subseteq f(T)$.
    These clauses are necessary because forbidding more colors cannot restore feasibility.
    They suffice because the test with $D=f(T)$ then succeeds.

    The next lemma deals with a vertex whose color has already been fixed.
    It permits this vertex to miss some vertices on the side of a component that it sees.

    \begin{lemma}\label{lem:nine-short-arm}
        Let $K$ be a connected bipartite graph with lists contained in $\mathcal P$, and let $t$ be an additional vertex of fixed color $a$ with a neighbor in $K$.
        Suppose that $K\cup\{t\}$ induces a bipartite graph with no induced path of length four starting at $t$.
        In polynomial time one can decide whether $K$ admits a list coloring compatible with $t$ and construct one if it exists.
    \end{lemma}
    \begin{proof}
        Put $U=N(t)\cap K$ and delete $a$ from the lists on $U$.
        The set $U$ lies on one side of the bipartition.
        For each component $H$ of $K-U$, let $A_H$ consist of the vertices of $H$ on the side opposite $U$, and put $B_H=H\setminus A_H$.
        Connectedness gives an edge from $U$ to $A_H$.
        All vertices of $A_H$ have the same neighborhood in $U$.
        Indeed, if some $u\in U$ has both a neighbor and a nonneighbor in $A_H$, a path between them in $H$ contains consecutive vertices $b,c,d$ with $ub$ an edge and $ud$ a nonedge, where $b,d\in A_H$.
        Then $t,u,b,c,d$ induce a path of length four, since $t$ misses $H$ and the other possible chords are excluded by bipartiteness.

        Write $T_H$ for this common nonempty neighborhood in $U$.
        The lists on $T_H$ are contained in $\mathcal P\setminus\{a\}$.
        Eliminate $H$ by the preceding construction with $T=T_H$ and parts $A_H,B_H$.
        Combining the clauses for all $H$ gives a $2$-SAT instance on $U$.
        From a satisfying assignment we recover the colorings of the components independently, since they have no edges between them.
    \end{proof}

    \begin{lemma}\label{thm:bip-nine}
        List $3$-coloring can be solved in polynomial time on bipartite $P_9$-free graphs.
        A coloring can be constructed in the same time bound whenever one exists.
    \end{lemma}
    \begin{proof}
        Treat the connected components separately and assume that $G$ is connected.
        Apply Lemma~\ref{lem:height} and return a coloring if the test succeeds.
        Otherwise every list coloring has nonzero signed sum on some induced cycle.
        Such a sum is divisible by three, since the color differences telescope modulo three, and is even, since the graph is bipartite.
        Every induced cycle has length at most eight, since its length is even and nine consecutive vertices of any longer induced cycle would induce a $P_9$.
        Thus a cycle with nonzero sum has length six or eight and signed sum $6$ or $-6$.

        Try all proper list colorings of all induced eight-cycles with nonzero signed sum.
        Only if these trials all fail do we try the corresponding colorings of induced six-cycles.
        In the latter trials we may use the fact that every list coloring of $G$ has signed sum zero on every induced eight-cycle.
        We give the extension test for a fixed trial.

        \emph{Contacts with the cycle.}
        Write $C=c_0\cdots c_{\ell-1}c_0$ for the chosen cycle, with indices taken modulo $\ell$ and the orientation chosen to give sum six.
        Translating the color names and all lists in $\mathbb Z_3$ and choosing the first vertex appropriately, the sequence of colors is $0,1,2,0,1,2$ if $\ell=6$ and $0,1,2,0,1,2,0,1$ if $\ell=8$.
        Indeed, there are no negative signs in the first case and exactly one in the second, where we start immediately after the negative edge.

        Call a vertex outside $C$ with a neighbor on $C$ a \emph{contact}, and write $R$ for the vertices outside $C$ with no neighbor on $C$.
        Remove the colors of the cycle neighbors of each contact from its list.
        Call contacts with a singleton list \emph{fixed} and those with a two-element list \emph{free}.
        Reject the trial whenever a list becomes empty.
        Delete the color of every fixed contact from the lists of its neighbors in $R$.
        Keep the contact lists as they stand, using clauses on the contacts to check the edges between them.

        Every contact $t$ starts an induced path of length at least four with all its other vertices on $C$.
        Indeed, its neighbors on $C$ have indices of the same parity, and cannot include the whole parity class because each class uses all three colors.
        For at least two neighbors, one gap between cyclically consecutive neighbors therefore has length at least four.
        Following $t$ by the first four vertices of this gap, including its first endpoint, gives the path.
        A contact with a unique cycle neighbor can be followed by $\ell-1$ consecutive vertices of $C$ starting at that neighbor.
        Since $R$ is anticomplete to $C$, there is no induced path of length four from $t$ with all its other vertices in $R$.
        Joining such a path to the first four edges of the path into $C$ would give an induced $P_9$.

        If a free contact $t$ sees a component $K$ of $G[R]$, it is complete to the side of $K$ that it sees.
        To prove this, first suppose $\ell=6$.
        The three vertices in each parity class have distinct colors, so $t$ has a single neighbor on $C$ and starts a path of length five into $C$.
        For $\ell=8$, a unique cycle neighbor would give a path of length seven into $C$, which a neighbor in $K$ would extend to a $P_9$.
        The only possible sets of cycle neighbors of a free contact meeting $R$ are therefore $\{c_0,c_6\}$ and $\{c_1,c_7\}$.
        Each has a gap of length six and gives a path of length six into $C$.
        In either case an induced path of length three from $t$ into $K$ would give an induced path of length at least eight in $G$.
        If $t$ missed a vertex on the side that it sees, a shortest path to that vertex in $G[K\cup\{t\}]$ would have odd length at least three, a contradiction.

        \emph{Components meeting at most one group of free contacts.}
        Consider a component $K$ of $G[R]$ with parts $A,B$, allowing $B=\varnothing$ when $K$ has one vertex.
        Let $T_A,T_B$ be the free contacts seeing $A,B$, respectively.
        They are disjoint by bipartiteness.
        If both are empty, some fixed contact $t$ sees $K$ by connectedness.
        Apply Lemma~\ref{lem:nine-short-arm} to $K$ and $t$, using the lists already reduced by all fixed contacts.
        This settles $K$ independently of the other components and the free contacts.

        We next show that we can either settle $K$ by clauses of size at most two or assume that each nonempty group has a common two-element list.
        For $\ell=8$, all contacts in one group see cycle vertices of the same parity, and the two possible pairs of cycle neighbors have opposite parities.
        Hence all contacts in that group have the same list.
        For $\ell=6$, if the contacts of a group all have the same cycle neighbor, they again have a common list.
        Otherwise, exchanging $A,B$ if needed, there are $s,t\in T_A$ with unique cycle neighbors $c_i,c_{i+2}$, respectively, after ordering the pair.
        Such an order exists because the two indices are distinct and have the same parity modulo six.
        For every $r\in A$, the vertices $c_i,s,r,t,c_{i+2},c_{i+3},c_{i+4},c_{i+5}$ in this order induce an eight-cycle.
        Indeed, $s,t$ see all of $A$, are nonadjacent and have no other cycle neighbors, and $r$ misses $C$.
        The four edges from $c_{i+2}$ back to $c_i$ on $C$ contribute four to the signed sum.
        As every induced eight-cycle has sum zero in any extension, all other signs are negative.
        Consequently $f(r)=i-2=i+1$ in $\mathbb Z_3$.
        Reject if this color is absent from a list on $A$.
        Fix this color on $A$ and remove it from the lists on $B$, since each vertex of $B$ has a neighbor in $A$ if $B$ is nonempty.
        All lists in $K$ now have size at most two, so we keep the vertices of $K$ and the clauses for their edges, including the edges to contacts, in the final $2$-SAT instance.

        Thus we may assume that each nonempty group has a common two-element list.
        If exactly one group is nonempty, eliminate $K$ using the construction preceding Lemma~\ref{lem:nine-short-arm}, taking the side seen by that group as the first part.

        \emph{Components meeting two groups of free contacts.}
        Suppose both groups are nonempty.
        Then $K$ has an edge $rs$ with $r\in A$ and $s\in B$.
        Here $\ell=6$, since for $\ell=8$ a free contact seeing $r$ would start a path of length six into $C$, which could be extended by $r,s$ to an induced $P_9$.

        We claim that $T_A$ is complete to $T_B$ in every trial that admits an extension.
        Suppose that $t\in T_A$ and $w\in T_B$ are nonadjacent, and let $c_i,c_j$ be their respective cycle neighbors.
        These vertices have opposite parities and hence are at distance one or three on $C$.
        If they are adjacent, follow $w,s,r,t$ by the five vertices of $C-c_j$ starting at $c_i$.
        The resulting path is induced since $t,w$ are nonadjacent with unique cycle neighbors, $r,s$ miss $C$, and $t$ misses $s$ and $w$ misses $r$ by bipartiteness.
        This gives a $P_9$.
        At distance three, the path $c_i,t,r,s,w,c_j$ together with either three-edge arc of $C$ induces an eight-cycle by the same nonadjacencies.
        Traverse this path in the displayed order in both cycles.
        The two return arcs have signed sums $3$ and $-3$, so the two cycles cannot both have sum zero.
        We reject the trial in this case.

        For each $a$ in the common list of $T_A$ and $b$ in the common list of $T_B$, test whether $K$ can be colored with $a$ forbidden throughout $A$ and $b$ forbidden throughout $B$.
        If the test fails, impose $(f(t)\ne a)\lor(f(w)\ne b)$ for every $t\in T_A$ and $w\in T_B$.
        For each group also test whether $K$ can be colored with both colors of its common list forbidden on the side that it sees, ignoring the other group.
        If the test fails, forbid the use of both colors in the tested group by the clauses described above.
        Each test takes polynomial time, and every extension satisfies the added clauses.

        Conversely, take an assignment of the contacts satisfying these clauses and the edge constraints.
        If both groups are monochromatic, the test for their two chosen colors guarantees an extension to $K$.
        Otherwise one group uses both its colors.
        Exchange $A,B$ and $T_A,T_B$ if necessary so that this group is $T_A$.
        Completeness forces every vertex of $T_B$ to use the remaining color $d$.
        The test forbidding both colors of $T_A$ on $A$ succeeded.
        In its coloring every vertex of $A$ has color $d$, and every vertex of $B$ avoids $d$ since it has a neighbor in $A$.
        This coloring therefore respects both groups.

        \emph{Combining the tests.}
        Solve the resulting $2$-SAT instance on the contacts and the components retained with two-element or smaller lists.
        From a satisfying assignment restore the eliminated components independently using the successful tests and then restore $C$.
        This gives a list coloring of $G$.
        Conversely, in each eight-cycle trial every extension survives all reductions, and the same holds in the six-cycle trials once all eight-cycle trials fail.
        If the height test fails and $G$ is colorable, some trial therefore succeeds.
        There are at most $O(n^8)$ cycles to consider, each with at most $3^8$ colorings.
        The tests and the construction of all the clauses take polynomial time in each trial.
    \end{proof}

\section{Contacts with expansions}\label{sec:sep}

    We prepare the separation argument.
    The first lemma supplies a bounded number of stable sets, independently of the lists.
    The second gives a bound for an arbitrary forbidden path $P_t$ in terms of the lengths of the induced paths available inside the sets.

    \begin{lemma}\label{lem:aux}
        If $G$ is $P_9$-free and every neighborhood induces a bipartite graph, a proper coloring of $G$ with at most $15$ colors can be found in polynomial time.
    \end{lemma}
    \begin{proof}
        In each component choose a vertex $v_1$ and give it color $1$.
        At step $i$ color the uncolored neighbors of $v_i$ in the current component with colors $2i,2i+1$, using bipartiteness of its neighborhood.
        For each remaining component separately, choose as $v_{i+1}$ a vertex just colored that has a neighbor in that component.
        Such a vertex exists by connectedness, since the old vertex $v_i$ has no remaining neighbor there.
        On each branch $v_1,\ldots,v_i$ followed by any vertex colored at step $i$ is an induced path, as all earlier neighborhoods have been removed.
        Thus $i\le7$.
        Reusing the same colors in different components at the same step creates no monochromatic edge.
        Each vertex is colored once, and the components and the required neighborhood bipartitions can be computed in polynomial time.
    \end{proof}

    The next lemma bounds the number of sets that can meet a component after the vertices meeting many sets have been removed.
    The relevant count is taken separately in each distance layer and each color class.

    \begin{lemma}\label{lem:pt-bfs}
        Let $G$ be a $P_t$-free graph with a proper $q$-coloring, where $t\ge 4$, and let $(A_i:i\in I)$ be a nonempty finite indexed family of nonempty vertex sets.
        Suppose that, for every $i\in I$ and every $x\notin A_i$ with a neighbor in $A_i$, there is an induced path of length $\ell$ starting at $x$ with all other vertices in $A_i$, where $\ell\ge 1$ and $2\ell+3\ge t$.
        Let $Q$ have vertex set $I$, with distinct $i,j$ adjacent if $A_i$ and $A_j$ intersect or an edge joins them.
        For $x\in V(G)$ put $I(x)=\{i\in I:N_G[x]\cap A_i\ne\varnothing\}$.
        Given $a>0$, put $S=\{x\in V(G):|I(x)|\ge a\}$.
        For every component $C$ of $G-S$ we have $|\bigcup_{x\in V(C)} I(x)|\le (t-1)q(a+\Delta(Q))$.
    \end{lemma}
    \begin{proof}
        Choose $z\in V(C)$ and let $L_k$ be the set of vertices at distance $k$ from $z$ in $C$.
        Since $C$ is induced in $G$, every shortest path in $C$ is induced in $G$, so $L_k$ is empty for $k>t-2$.
        Put $B_k=\bigcup_{j=0}^k L_j$, $D_k=\bigcup_{v\in B_k} I(v)$ and $D_{-1}=\varnothing$.
        Fix a layer $L_k$ and a color class $X$ of the given coloring.
        For $x\in L_k\cap X$ write $J_x=I(x)\setminus D_{k-1}$.

        We show that if $i\in J_x\setminus J_y$ and $j\in J_y\setminus J_x$ for two vertices $x,y\in L_k\cap X$, then $ij\in E(Q)$.
        Here $x\ne y$ and $k\ge 1$ since $L_0=\{z\}$.
        Neither $A_i$ nor $A_j$ meets or has a neighbor in $B_{k-1}$.
        Thus $x\notin A_i$ and $y\notin A_j$ since both $x$ and $y$ have neighbors in $B_{k-1}$.
        Moreover $y$ misses $A_i$ and lies outside it, and $x$ misses $A_j$ and lies outside it.
        Take a shortest $x$--$y$ path with interior in $B_{k-1}$.
        It exists since $G[B_{k-1}]$ is connected, is induced, and has length at least two since $x,y\in X$.
        If $ij\notin E(Q)$, extend this path at $x$ by $\ell$ edges into $A_i$ and at $y$ by $\ell$ edges into $A_j$.
        The two extensions are induced by hypothesis and anticomplete to each other away from $x,y$ by the definition of $Q$.
        The preceding restrictions on $B_{k-1},x,y$ exclude all other possible chords or repetitions.
        The resulting induced path has at least $2\ell+3\ge t$ vertices, a contradiction.

        Let $U=\bigcup_{x\in L_k\cap X}J_x$.
        If $U\ne\varnothing$, choose an inclusion-minimal subfamily $J_{x_1},\ldots,J_{x_m}$ covering $U$.
        By minimality some $i\in J_{x_1}$ belongs to no other member of the subfamily.
        For any $j\in U\setminus J_{x_1}$, choose $b\ge 2$ with $j\in J_{x_b}$.
        The preceding assertion applied to $x_1,x_b$ gives $ij\in E(Q)$.
        Hence $|U|\le |J_{x_1}|+\Delta(Q)\le a+\Delta(Q)$, since $x_1\notin S$.
        The same bound holds if $U=\varnothing$.
        Summing over the $q$ classes and at most $t-1$ layers proves the lemma.
    \end{proof}

    We first bound the length of an induced path in the graph of touching expansions.
    We then use this bound to separate two subfamilies of a family of small maximum degree.

    \begin{lemma}\label{lem:pt-pair}
        Let $G$ be a $P_9$-free graph in which every open neighborhood induces a bipartite graph, and let $Q$ be the graph on a family of cores in which two distinct cores are adjacent if their expansions touch.
        Then $Q$ is $P_5$-free.
        Let $N\ge 1$, $c>0$ and $\mathcal U\subseteq V(Q)$ with $|\mathcal U|\ge cN$.
        If every closed neighborhood in $Q[\mathcal U]$ has size at most $cN/20$, then in polynomial time one can find two disjoint anticomplete subsets of $\mathcal U$ in $Q$, each of size at least $cN/8$.
    \end{lemma}
    \begin{proof}
        Suppose that $H_1,\ldots,H_5$ induce a path in $Q$ in this order.
        The union of their expansions induces a connected graph.
        In this graph take a shortest path from $A(H_1)$ to $A(H_5)$.
        Give its ends indices $1,5$ and each internal vertex the index of any expansion containing it.
        Indices on an edge differ by at most one since nonconsecutive expansions are anticomplete.
        Hence the path has at least four edges.
        By minimality all its internal vertices lie outside the two end expansions, only the first internal vertex sees $A(H_1)$, and only the last sees $A(H_5)$.
        Remove the ends and extend the remaining path at its two ends by three edges into the respective expansions, using the extension property of a core.
        The new path is induced by the preceding restrictions and the anticompleteness of the two end expansions.
        It has at least $2+3+3=8$ edges, a contradiction.

        Write $J=Q[\mathcal U]$ and $m=|\mathcal U|$.
        Call a component heavy if it has more than $m/2$ vertices.
        If a heavy component $D_1$ exists, choose $v_1\in V(D_1)$.
        At step $i$ remove $T_i=N_J(v_i)\cap V(D_i)$ from the current heavy component $D_i$.
        If a heavy component $D_{i+1}$ remains, it is contained in $D_i-T_i$.
        Some $v_{i+1}\in T_i$ sees $D_{i+1}$ since $D_i$ is connected and $T_i$ is nonempty.
        Indeed, $D_1$ has at least two vertices by $1\le cN/20\le m/20$, and each later $v_i$ was chosen with a neighbor in $D_i$.
        These choices form an induced path since $v_{i+1}$ lies in $D_i$ and avoids all earlier removed neighborhoods within the successive heavy components.
        No choice repeats since $v_1$ becomes isolated after the first removal and each later $v_i$ has already been removed.
        Thus a heavy component cannot remain after four steps.
        At least $m-4cN/20\ge 4m/5$ vertices survive.
        Take components until their total size first reaches $m/8$.
        Their union has size at most $5m/8$, so both this union and the union of the other surviving components have size at least $m/8$.
        They are anticomplete and can be found by the indicated component searches.
    \end{proof}

    We next group vertices by their neighborhoods in the cores and by their contacts with the expansions.
    The small degree bound allows us to distinguish many different profiles by sampling pairwise anticomplete expansions.

    \begin{lemma}\label{lem:pt-packing}
        For every rational $0<\varepsilon<1$ there exist a rational $\delta_0=\delta_0(\varepsilon)>0$ and an integer $K=K(\varepsilon)$ with the following property.
        Let $G$ be $P_9$-free and let $\mathcal F$ be a family of at most $N$ cores of order at most nine, where $N\ge 1$.
        Suppose that every closed neighborhood in the graph of touching expansions on $\mathcal F$ has size at most $\delta_0N$.
        Let $S\subseteq V(G)\setminus\bigcup_{H\in\mathcal F} A(H)$ be stable.
        In polynomial time one can partition $S$ into at most $K$ classes such that, for any $x,y$ in one class, all but at most $\varepsilon N$ members $H$ of $\mathcal F$ satisfy both of the following conditions.
        \begin{enumerate}
            \item $x$ sees $A(H)$ if and only if $y$ sees $A(H)$.
            \item $N_G(x)\cap H=N_G(y)\cap H$.
        \end{enumerate}
    \end{lemma}
    \begin{proof}
        Order each core arbitrarily and repeat its first vertex as needed to obtain nine positions.
        The profile of $x\in S$ has one entry for each $H\in\mathcal F$.
        This entry consists of the indicator of seeing $A(H)$ and the nine indicators of adjacency to the vertices in the specified positions.
        The distance between two profiles is the number of cores at which their entries differ.

        Consider any $r$ cores with pairwise anticomplete expansions and fix one of the ten indicators.
        For each $x\in S$ take the set of indices in $\{1,\ldots,r\}$ on which this indicator is one.
        No four indices are shattered, that is, the intersections of these sets with any four indices do not include all their subsets.
        Indeed, for the first indicator let $W_i$ be the expansion of the $i$th core, and for any other indicator let $W_i$ consist of the single vertex in the corresponding position.
        In either case the $W_i$ are connected and pairwise anticomplete.
        If four indices were shattered, relabel them $1,2,3,4$.
        Choose distinct $x_1,\ldots,x_5\in S$ seeing precisely the sets indexed by $\{1\},\{1,2\},\{2,3\},\{3,4\},\{4\}$, respectively, among these four sets.
        For each $1\le i\le 4$ take a shortest $x_i$--$x_{i+1}$ path with interior in $W_i$.
        Each has length at least two since $S$ is stable.
        Their concatenation is induced since the $W_i$ are pairwise anticomplete, $S$ is stable and disjoint from them, and each $x_j$ misses all $W_i$ except those used by its incident paths.
        This gives at least eight edges, a contradiction.

        A family of subsets of an $r$-element set shattering no set of size $d+1$ has at most $\sum_{j=0}^d\binom{r}{j}$ members.
        To see this, the bound holds for $r=0$ or $d=0$ since in the latter case no two members can differ.
        For $r,d>0$, remove the last element from all members and count the distinct resulting sets, then count those occurring twice.
        The first family shatters no set of size $d+1$, and the second shatters no set of size $d$ since adjoining the last element would give a shattered set of size $d+1$ in the original family.
        Induction and Pascal's identity give the bound.
        Thus the number of different profiles restricted to these $r$ cores is at most $\bigl(\sum_{j=0}^3\binom{r}{j}\bigr)^{10}$.

        Choose a positive integer $m$ so large that, with $r=\lceil 8m/\varepsilon\rceil$, this last bound is less than $K=2^m$.
        Such an $m$ exists because the bound grows polynomially in $m$ for fixed $\varepsilon$.
        Set $\delta_0=\varepsilon/(8r^2)$.
        Suppose that $K$ vertices have pairwise profile distances greater than $\varepsilon N/2$.
        Then $|\mathcal F|>\varepsilon N/2$.
        Sample $r$ members of $\mathcal F$ independently and uniformly with replacement.
        The probability that a given pair of samples coincide or have touching expansions is at most $\delta_0 N/|\mathcal F|<2\delta_0/\varepsilon$.
        The probability that some such pair occurs is at most $\binom r2 2\delta_0/\varepsilon<1/4$.
        For each pair of the chosen vertices, the probability that their profiles agree on all sampled members is at most $(1-\varepsilon/2)^r\le e^{-4m}$ since $|\mathcal F|\le N$.
        The probability of any such agreement is at most $\binom K2 e^{-4m}<1/4$.
        Hence some sample consists of pairwise anticomplete expansions and distinguishes all $K$ profiles, contrary to the bound just proved.

        Greedily select a maximal subset of $S$ whose members have pairwise profile distances greater than $\varepsilon N/2$.
        There are fewer than $K$ selected vertices.
        Assign each vertex to a selected vertex at distance at most $\varepsilon N/2$.
        The triangle inequality gives the two conditions with at most $\varepsilon N$ exceptions in total for each pair in one class.
        The algorithm only computes and compares profiles.
    \end{proof}

\section{Prescribing colors on a separator}\label{sec:sparse}

    Let $\mathcal C$ be the family of cores in $G$, counted by vertex sets, and put $N=|\mathcal C|>0$.
    Let $Q$ be the graph on $\mathcal C$ in which two distinct cores are adjacent if their expansions touch.
    We show how to branch when few pairs of expansions touch.
    Fix
    $\alpha=1/1024$, $\varepsilon=\alpha/100$,
    $\delta=\min\{\varepsilon,\delta_0(\varepsilon)\}$ and $\theta=\delta/8$,
    where $\delta_0$ is as in Lemma~\ref{lem:pt-packing}.
    Suppose that the number of ordered pairs $(H,K)\in\mathcal C^2$ with $A(H)$ touching $A(K)$, including pairs with $H=K$, is less than $\theta N^2$.
    Omit from consideration each core whose closed neighborhood in $Q$ has more than $\delta N$ members.
    Fewer than $N/8$ cores are omitted, and we denote the remaining family by $\mathcal F$.
    No vertices are deleted at this step.

    For $v\in V(G)$ let $I(v)=\{H\in\mathcal F:N_G[v]\cap A(H)\ne\varnothing\}$ and set $S=\{v:|I(v)|\ge\alpha N\}$.
    If $v\in A(H)$ for $H\in\mathcal F$, then $I(v)$ is contained in the closed neighborhood of $H$ in $Q[\mathcal F]$.
    Since $\delta<\alpha$, the set $S$ is disjoint from all expansions in $\mathcal F$.
    By Lemmas~\ref{lem:aux}, \ref{lem:expanded-core} and~\ref{lem:pt-bfs}, applied with $t=9$, $q=15$, $\ell=3$ and $a=\alpha N$, each component of $G-S$ meets the expansions of at most $8\cdot15(\alpha+\delta)N$ members of $\mathcal F$.
    Even counting the omitted cores, every such component contains fewer than $N/2$ cores.

    We partition $S$ into at most $15$ stable sets by Lemma~\ref{lem:aux}, and partition each of these by Lemma~\ref{lem:pt-packing} with parameter $\varepsilon$.
    Fix a nonempty resulting class $X$.
    For any $x,y\in X$ we have $|I(x)\cap I(y)|\ge (\alpha-\varepsilon)N$.
    In particular, given two cores of $\mathcal F$, we can join any two distinct vertices of $X$ by an induced path of length at least two with interior in an expansion anticomplete to both specified expansions.
    Indeed, we may discard the two closed neighborhoods in $Q[\mathcal F]$ and still have a common member, since $2\delta<\alpha-\varepsilon$.
    Take a shortest path through its connected expansion, using stability of $X$.

    The next lemma replaces approximate agreement within $X$ by exact agreement on a large subfamily.
    A vertex that misses one of the selected neighbors either misses an entire three-edge extension or supplies a two-edge extension of its own.
    We count these two types of exceptions separately.

    \begin{lemma}\label{lem:nine-agree}
        We can partition $X$ into at most two sets $Y$, each with a set $W_Y$ of common neighbors that meets the expansions of at least $\alpha N/32$ distinct cores.
        The partition and the sets $W_Y$ can be found in polynomial time.
    \end{lemma}
    \begin{proof}
        For $p\in X$ and $H\in\mathcal F$ put $V_H(p)=\top$ if $p$ sees $H$ and $V_H(p)=N(p)\cap A(H)$ otherwise.
        Order sets by inclusion and put $\top$ above all sets.
        Use the coordinatewise order on these profiles.

        If $V_H(p)\not\le V_H(q)$, there is an induced path of length three from $p$ into $A(H)$ whose other vertices are all missed by $q$.
        Indeed, $q$ misses $H$.
        If $p$ sees $H$, the core condition applies to the nonempty stable set $N(p)\cap H$ and gives the required path inside $\{p\}\cup H$.
        Otherwise choose $a\in V_H(p)\setminus V_H(q)$.
        As $a$ sees an edge of $H$ but cannot see all of the nonbipartite graph $G[H]$, connectedness gives adjacent $b,c\in H$ seen and missed by $a$, respectively.
        Then $p,a,b,c$ is the required path.

        Choose $x\in X$ with minimal profile.
        For every $y\in X$, there are at most $\delta N$ cores $H\in\mathcal F$ for which $V_H(x)\not\le V_H(y)$.
        If there is any such core, minimality gives a core $K$ with $V_K(y)\not\le V_K(x)$.
        Every such $H$ must be in the closed neighborhood of $K$ in $Q[\mathcal F]$.
        Otherwise join $x,y$ through a third expansion as above and extend at both ends by the two paths of length three in $A(H),A(K)$.
        The three expansions are pairwise anticomplete and each extension misses the opposite end, giving an induced path of length at least $3+2+3=8$.

        At least $\alpha N/2$ members of $I(x)$ are seen by $x$ in their cores, or at least $\alpha N/2$ are seen only in the part of the expansion outside the core.
        Choose a subfamily $\mathcal D$ of at least this size consisting of one of the two types.
        For each $H\in\mathcal D$ we select a neighbor $a_H$ of $x$ in $A(H)$ and specify when a vertex of $X$ is called regular at $H$.
        A vertex $y$ missing $a_H$ will be said to have a miss of the first or second kind, as follows.

        \emph{Direct contact.}
        If $x$ sees each core in $\mathcal D$, choose an induced path $x,a_H,b_H,c_H$ into $H$ by the core condition.
        A vertex $y$ is regular at $H$ if $N(y)\cap H=N(x)\cap H$.
        A miss is of the first kind if $y$ misses both $b_H,c_H$, and of the second kind otherwise.
        In the latter case $y$ sees exactly one end of $b_Hc_H$, since $y\notin A(H)$.

        \emph{Contact outside the core.}
        If $x$ misses each core in $\mathcal D$, take any $a_H\in N(x)\cap A(H)$.
        A vertex $y$ is regular at $H$ if it sees $a_H$ and misses $H$.
        A miss is of the first kind if $y$ misses $H$ and of the second kind if it sees $H$.

        In both cases $x$ is regular everywhere in $\mathcal D$ and every regular vertex sees $a_H$.
        Put $\rho=\varepsilon+\delta$.
        Each $y\in X$ fails to be regular at at most $\rho N$ members of $\mathcal D$.
        In the direct case this follows from Lemma~\ref{lem:pt-packing}.
        In the other case that lemma bounds the number of cores seen directly by $y$ in $\mathcal D$ by $\varepsilon N$, and every first-kind miss witnesses $V_H(x)\not\le V_H(y)$.

        We will use two consequences of the definitions.
        \begin{enumerate}
            \item If $y$ has a miss of the first kind at $H$ and $z$ is regular there, then $z$ starts an induced path of length three into $A(H)$ whose other vertices are missed by $y$.
            In the direct case take $z,a_H,b_H,c_H$.
            In the other case both $y,z$ miss $H$, so we may continue from $z,a_H$ along an edge of $H$ whose ends are seen and missed by $a_H$, in that order.
            \item If $y$ has a miss of the second kind at $H$, then $y$ starts an induced path of length two into $A(H)$ whose two other vertices are missed by every vertex regular there.
            In the direct case use $b_H,c_H$ in the order starting with the neighbor of $y$.
            In the other case take the first two edges of the path into $H$ given by the core condition for $N(y)\cap H$.
        \end{enumerate}

        Let $\mathcal L$ consist of the cores at which some vertex has a miss of the first kind, and choose such a witness $y_H$ for each $H\in\mathcal L$.
        For $H,K\in\mathcal L$ with anticomplete expansions, $y_H$ cannot be regular at $K$ while $y_K$ is regular at $H$.
        Otherwise the witnesses are distinct and the first consequence gives opposite three-edge extensions.
        A joining path through a third expansion again produces an induced path of length at least eight.
        Among ordered pairs in $\mathcal L^2$, at most $|\mathcal L|\delta N$ have touching expansions, including equal pairs, and at most $|\mathcal L|\rho N$ have $y_H$ not regular at $K$.
        Allowing both orders gives $|\mathcal L|\le(\delta+2\rho)N$.

        On $\mathcal D\setminus\mathcal L$ join two cores if their expansions are anticomplete and a single vertex of $X$ has misses of the second kind at both.
        Take a maximal matching $\mathcal M$ of this graph, fixing a witness $y_e$ for each matched pair $e$.
        We claim that $|\mathcal M|\le(2\delta+2\rho)N$.
        Suppose two matched pairs $e=\{H_1,H_2\}$ and $f=\{K_1,K_2\}$ have all four expansions pairwise anticomplete, with $y=y_e$ regular at both members of $f$ and $z=y_f$ regular at both members of $e$.
        The vertices $x,y,z$ are distinct, and $y,a_{K_1},x,a_{H_1},z$ is an induced path.
        Indeed, $y$ misses $a_{H_1}$, $z$ misses $a_{K_1}$, and $x,y,z$ are stable.
        Extend it at $y$ by two edges in $A(H_2)$ and at $z$ by two edges in $A(K_2)$, using the second consequence.
        Each extension misses the other two vertices of $X$ on the path, since both are regular at the corresponding core.
        The expansions are pairwise anticomplete, so we have an induced path of length $2+4+2=8$, a contradiction.
        For each $e$, at most $2\delta N$ matched pairs contain a core in the closed neighborhood of either member of $e$, since matched pairs are disjoint.
        Also $y_e$ fails to be regular at a member of at most $\rho N$ matched pairs.
        Counting ordered pairs of matched pairs and allowing both directions for the latter exception proves the claim.

        Remove from $\mathcal D$ the members of $\mathcal L$ and all endpoints of $\mathcal M$.
        At least $(\alpha/2-5\delta-6\rho)N\ge\alpha N/4$ cores remain.
        Apply Lemma~\ref{lem:pt-pair} with $c=\alpha/4$, using $\delta\le\alpha/100<c/20$.
        It gives two subfamilies of at least $\alpha N/32$ cores each with no touching expansions across them.
        No vertex of $X$ misses a selected neighbor in each of the two subfamilies, since such misses would be of the second kind and would give an edge disjoint from the maximal matching.
        Assign each vertex to a subfamily on which it sees all the selected neighbors, breaking ties arbitrarily.
        For each resulting part $Y$, let $W_Y$ be the set of these selected neighbors.
        All steps require only profile comparisons, adjacency tests and the indicated polynomial-time constructions.
    \end{proof}

    \begin{lemma}\label{lem:sparse}
        Under the hypotheses of this section we can construct in polynomial time a bounded family of prescriptions covering the instance.
        Each prescription either includes $S$ in its domain or meets the expansions of at least $\alpha N/32$ cores.
    \end{lemma}
    \begin{proof}
        The partitions above and Lemma~\ref{lem:nine-agree} divide $S$ into at most $b=30K(\varepsilon)$ parts $Y$.
        For each nonempty part try the three constant prescriptions on $W_Y$.
        These cover every coloring that is nonconstant on at least one part, since two differently colored vertices force their common neighbors to have the third color.
        For the remaining colorings try every assignment of one color to each part, including the empty assignment when $S$ is empty.
        This gives at most $3b+3^b$ prescriptions.
    \end{proof}

\section{Selecting bounded sets from touching expansions}\label{sec:exposure}

    An edge between two expansions need not have either end in a core.
    We show how to select one vertex per expansion on each of two copies of the family so that a positive fraction of the selected pairs are edges, unless some vertex already belongs to many expansions.

    In this section let $\mathcal H$ be a nonempty family of $N$ sets $H$, each inducing a connected graph on at most $h$ vertices.
    Each $H$ has an expansion $A(H)$ containing $H$, and every vertex of $A(H)\setminus H$ has a neighbor in $H$.
    For the family of cores we take $h=9$.
    A \emph{marked set} consists of $H$ and a specified vertex $z(H)\in A(H)$.
    Its vertex set is $H\cup\{z(H)\}$, and the mark may lie in $H$.
    We keep the identity of $H$ when working with its marked set.

    \begin{lemma}\label{lem:bounded-exposure}
        Fix an integer $h\ge1$ and a rational $0<\theta\le1$.
        Let $G$ be $P_9$-free and suppose that $A(H)$ touches $A(K)$ for at least $\theta N^2$ ordered pairs $(H,K)\in\mathcal H^2$, counting pairs with $H=K$.
        Put $\rho=\theta/4$ and $\delta=\rho^{16}/(2\cdot16^2(h+2)^2)$.
        In polynomial time one can find one of the following.
        \begin{enumerate}
            \item A vertex belonging to at least $\delta N$ expansions.
            \item Maps $x,y$ on $\mathcal H$ with $x(H),y(H)\in A(H)$ for each $H$, such that $x(H)y(K)\in E(G)$ for at least $\delta N^2$ ordered pairs $(H,K)\in\mathcal H^2$.
        \end{enumerate}
    \end{lemma}
    \begin{proof}
        Choose $H_1,\ldots,H_{16}$ independently and uniformly from $\mathcal H$, allowing repetitions.
        We first show that with probability at least $\rho^{16}$ every two consecutive expansions touch.
        Starting with $\mathcal H$, repeatedly remove a set whose expansion touches fewer than $\rho N$ remaining expansions, including its own.
        Each removal loses fewer than $2\rho N$ ordered pairs.
        As $2\rho<\theta$, a nonempty subfamily remains.
        It has at least $\rho N$ members, and from any one of them there are at least $\rho N$ choices for a next member with a touching expansion.
        Thus at least $(\rho N)^{16}$ sequences have the desired property.

        For each ordered pair $(H,K)$ with touching expansions fix $p(H,K)\in A(H)$ and $q(H,K)\in A(K)$ that are equal or adjacent.
        For all other pairs choose the two vertices arbitrarily in their respective expansions.
        Let $B_i$ consist of $H_i$ together with $q(H_{i-1},H_i)$ if $i>1$ and $p(H_i,H_{i+1})$ if $i<16$.
        Each $G[B_i]$ is connected since every added vertex outside $H_i$ has a neighbor in $H_i$.

        Whenever all consecutive expansions touch, so do all consecutive sets $B_i$.
        In that case some $B_i,B_j$ with $j-i\ge3$ must touch.
        Otherwise take a shortest path from $B_1$ to $B_{16}$ in the graph induced by the union of the $B_i$.
        The path exists by connectedness, and its ends are distinct since $B_1,B_{16}$ are disjoint.
        Assign indices $1$ and $16$ to its ends and to each internal vertex any index of a set containing it.
        The indices on each edge differ by at most two, so the path has at least $\lceil15/2\rceil=8$ edges.
        This shortest path is induced in $G$, a contradiction.

        List the vertices of $H_i$ in a fixed order, filling unused positions up to $h$ with its first vertex.
        Append the two witnesses defining $B_i$, using the first vertex of $H_i$ for a missing witness at either end of the sequence.
        By the union bound there are $i,j$ with $j-i\ge3$ and an entry in each of their lists for which the probability of equality or adjacency is at least $\rho^{16}/(16^2(h+2)^2)=2\delta$.
        This probability is taken over the original independent choices, without conditioning on consecutive expansions touching.
        Each entry depends on the set at its own index and at most one neighboring choice, so the two entries depend on disjoint sets of random choices.
        By averaging we can fix the at most two neighboring choices while preserving the lower bound $2\delta$.
        The entries now define maps $x(H_i),y(H_j)$ on two independent uniform arguments.

        If the probability of equality is at least $\delta$, some fixed value of $y$ is attained by $x$ on at least $\delta N$ members, yielding the first outcome.
        Otherwise the probability of adjacency is at least $\delta$.
        Enumerating the indices, their entries and the at most two neighboring choices, and then counting ordered pairs, finds the required vertex or maps deterministically in polynomial time.
    \end{proof}

    We next give a refinement procedure for bipartite graphs.
    Scott, Seymour and Spirkl~\cite[1.7]{SSS} proved that excluding a fixed induced bipartite forest and bounding the density away from one yields an anticomplete pair of linear size on both sides.
    We include a constructive proof for $P_9$, using a greedy embedding as in their sparse or dense reduction~\cite[2.1]{SSS}.

    \begin{lemma}\label{lem:dense-rectangle}
        For every rational $0<\tau<1$ there exists $a(\tau)>0$ with the following property.
        Given a $P_9$-free bipartite graph with nonempty parts $X,Y$, one can find in polynomial time $X'\subseteq X$ and $Y'\subseteq Y$ with $|X'|\ge a(\tau)|X|$ and $|Y'|\ge a(\tau)|Y|$ such that $X',Y'$ are anticomplete or the edge density between them is at least $1-\tau$.
    \end{lemma}
    \begin{proof}
        Write $G$ for the given bipartite graph.
        Set $d=\min\{\tau,1/1024\}$.
        Try to embed the nine vertices of a path in order, starting with a vertex in $X$.
        Each position initially has the whole corresponding part as its candidate set.
        At each step choose a candidate that leaves at least a $d$-fraction of the current candidates at each later position on the opposite side, retaining neighbors for the next position and nonneighbors for all other positions.
        Candidates on the same side are unchanged.
        There is no need to remove the chosen vertex from the other candidate sets on its side.
        Indeed, a completed embedding would be injective since two distinct positions on the same side have different neighborhoods in $P_9$.
        Thus some step fails.

        At the first failed step every candidate fails for some later position on the opposite side.
        There are at most four such positions, since the path starts on the side with five positions.
        Thus at least a quarter of the candidates fail for one fixed position.
        Each candidate set has retained at least a $d^8$-fraction of its original side.
        Thus we obtain a pair of sets of relative sizes at least $d^8/4$ on both sides.
        The density between them is less than $d$ if the failure concerns the next position and greater than $1-d$ otherwise.
        If the density is greater than $1-d$, we are done.

        Suppose the density is less than $d$.
        Within this pair delete from each side the vertices of degree more than $4d$ times the size of the opposite side of this sparse pair before these deletions.
        Each side retains at least three quarters of its vertices.
        Give each remaining side weight $1/2$, distributed uniformly.
        Each open neighborhood in the remaining graph has weight at most $(1/2)(4d)/(3/4)<4d$.
        Keep these weights fixed throughout the next procedure.

        Call a component heavy if its weight is greater than $1/2$.
        There is at most one such component.
        If one exists, denote it by $H_1$ and take $v_1\in H_1$.
        At step $i$, with current heavy component $H_i$, remove from $H_i$ the set $T_i=N_G(v_i)\cap V(H_i)$.
        For $i=1$ this set is nonempty, since no single vertex has weight greater than $1/2$.
        For $i>1$ the vertex $v_i$ lies outside $H_i$ and has a neighbor in it by construction.
        If a heavy component $H_{i+1}$ remains, it is contained in $H_i-T_i$.
        As $H_i$ is connected, some $v_{i+1}\in T_i$ has a neighbor in $H_{i+1}$.
        Continue with this choice.

        The vertices $v_1,\ldots,v_{i+1}$ form an induced path.
        Indeed, $v_{i+1}$ is adjacent to $v_i$ and belongs to $H_i$, which misses the neighborhoods of all earlier vertices.
        The vertex $v_1$ is isolated after the first removal and every other chosen vertex has already been removed, so no vertex is repeated.
        A heavy component after eight steps would give a choice of $v_9$, a contradiction.

        The surviving weight is at least $1-32d>7/8$.
        Take components until their total weight first reaches $1/8$.
        Their union has weight at most $5/8$, since the last component has weight at most $1/2$.
        This union and the union of the remaining components are anticomplete, each of weight at least $1/8$.
        In each union some side has weight at least $1/16$.
        If the chosen sides are the same, the other side still has weight at least $1/2-32d>3/8$ overall and can be used in one of the unions.
        We have thus found anticomplete sets on opposite sides, each of weight at least $1/16$.
        Each retains at least one eighth of its side after the degree deletions.
        Consequently $(d^8/4)(3/4)(1/8)\ge d^8/64$, so we can take $a(\tau)=d^8/64$.
        Each step can be implemented by scanning the candidates or the connected components.
    \end{proof}

    We next explain how to preserve a nonempty relation when refining the two families.
    An empty rectangle provided by Lemma~\ref{lem:dense-rectangle} can be used to increase the density on a different rectangle.

    \begin{lemma}\label{lem:positive-rectangle}
        For fixed rational $0<d,\tau<1$ there is $b(d,\tau)>0$ with the following property.
        In a $P_9$-free bipartite graph of density at least $d$ between two nonempty parts, one can find in polynomial time a pair of subsets of density at least $1-\tau$, each containing at least a $b(d,\tau)$-fraction of its part.
    \end{lemma}
    \begin{proof}
        Write $a$ for a positive rational lower bound on the fraction in Lemma~\ref{lem:dense-rectangle} for $\tau$, with $a\le1/2$, and put $\rho=a/2$.
        Apply that lemma to the current pair.
        If its output has density at least $1-\tau$, keep that output and stop.
        Otherwise it gives an empty rectangle.
        On each side of current size $m$, retain exactly $\lceil\rho m\rceil$ vertices of the empty rectangle.
        This is possible since $\rho\le a$.
        If $m\ge2$ then $\lceil\rho m\rceil\le m/2+1/2$, so every nonempty complement has size at least $\rho m$.
        For $m=1$ the complement is empty.

        The two divisions partition the current pair into at most four nonempty rectangles.
        The chosen empty rectangle occupies at least a $\rho^2$-fraction of the area, so some other rectangle has density at least $D/(1-\rho^2)$, where $D\ge d$ is the current density.
        Continue on a densest such rectangle.
        Each step of this kind increases the density by at least $d\rho^2$ and retains at least a $\rho$-fraction of each side.
        There are at most $\lceil1/(d\rho^2)\rceil$ such steps, so $b(d,\tau)=a\rho^{\lceil1/(d\rho^2)\rceil}$ suffices.
    \end{proof}

    Order the vertices of each marked set by listing the vertices of $H$ first and appending the mark if it lies outside $H$.
    Record the position of the mark.
    The matrix of two disjoint marked sets has entry $ij$ equal to one if their vertices in positions $i,j$ are adjacent and zero otherwise.

    \begin{lemma}\label{lem:marked-families}
        Suppose that the hypotheses of Lemma~\ref{lem:bounded-exposure} hold, and that $G[N(v)]$ is bipartite for every vertex $v$.
        For each fixed integer $r\ge1$ and rational $0<\varepsilon<1$, there is a constant $c=c(h,\theta,r,\varepsilon)>0$ such that one of the following can be found in polynomial time.
        \begin{enumerate}
            \item A vertex belongs to at least $cN$ expansions.
            \item There are $r$ groups of marked sets on each of two sides, each side drawn from a copy of $\mathcal H$.
            Each group contains marked sets for at least $cN$ distinct members of $\mathcal H$, each used once.
            The vertex sets used by different groups are disjoint.
            On each side the ordered marked sets have the same labelled induced graph and mark position.
            For each pair of distinct groups there is a prescribed zero-one matrix, transposed when reversing the order of the groups.
            Every actual matrix is entrywise at most the prescribed matrix, and each member of either group realizes the prescribed matrix with all but at most an $\varepsilon$-fraction of the opposite group in the pair.
            Between groups on different sides the entry for the two marks is always one in the prescribed matrix.
        \end{enumerate}
    \end{lemma}
    \begin{proof}
        Assume we obtain the second outcome of Lemma~\ref{lem:bounded-exposure}, and use $x$ on the first copy of $\mathcal H$ and $y$ on the second as marks.
        Write $s=h+1$ and $q=2r$.
        Use the auxiliary coloring of Lemma~\ref{lem:aux}.
        Classify the marked sets on each side by their labelled induced graphs, mark positions and auxiliary colors at all positions.
        The number of classes on each side is at most $M=s^2 2^{\binom{s}{2}}15^s$, counting the possible orders, marks, graphs and auxiliary colorings.
        Select a pair of classes accounting for as many adjacent pairs of marks as possible.
        They contain at least $dN^2$ adjacent pairs, where $d=\delta/M^2$.
        Thus each class occupies at least a $d$-fraction of its side, and their density of adjacent marks is at least $d$.
        The two classes have different auxiliary colors at the marks.
        Consequently the graph on these classes defined by adjacency of the marks is bipartite and $P_9$-free.
        Indeed, an induced $P_9$ cannot use two copies of the same mark, since two such copies have identical open neighborhoods.
        It would therefore project to an induced $P_9$ in $G$, since the marks on either side form a stable set and the two sides use disjoint sets of marks.

        We specify the parameters for the subsequent refinements.
        Put $p=q^{-s}$, $t=s^2\binom q2$ and $\eta=\varepsilon/(4qs^2)$.
        Starting with $i=t$ and proceeding down to $1$, choose $\tau_i=\eta\prod_{j>i}a_j^2$, where $a_j\in(0,1]$ is a rational lower bound on the fraction in Lemma~\ref{lem:dense-rectangle} for $\tau_j$.
        Define $A=\prod_{i=1}^t a_i$, $\tau_0=\eta(pA/2)^2$ and $\beta=d b(d,\tau_0)$.
        Apply Lemma~\ref{lem:positive-rectangle} to the two selected classes with parameters $d,\tau_0$.
        Denote the resulting families by $\mathcal F,\mathcal J$.
        Each has size at least $\beta N$, and the marks have density at least $1-\tau_0$ between them.

        Set $\gamma=\beta p^2/(8qs)$.
        If a vertex belongs to at least $\gamma N$ expansions, return this vertex.
        We now construct $r$ groups from $\mathcal F$ and $r$ from $\mathcal J$, keeping the sets of vertices of different groups disjoint.
        Assign each vertex of $G$ independently and uniformly to one of the $q$ groups.
        A marked set is kept in a group on its side precisely when all its vertices are assigned to that group.
        For a group drawn from a family of size $m$, let $Z$ be its number of retained sets.
        Then $\mathbb E Z\ge pm$.
        Each vertex occurs in at most $\gamma m/\beta$ of these $m$ marked sets.
        Indicators for disjoint sets are independent, so summing over ordered pairs of intersecting sets, including identical pairs, gives $\operatorname{Var}Z\le s\gamma m^2/\beta$.
        The expected sum over the $q$ groups of $(Z-\mathbb E Z)^2/(pm)^2$ is therefore at most $1/8$.
        By assigning the vertices one at a time so as not to increase the conditional expectation, we can retain at least $pm/2$ sets in every group.
        These conditional expectations are computable by summing over single sets and pairs of sets of size at most $s$.
        For each union the probability is zero if some assigned vertex is in the wrong group, and otherwise it is $q^{-k}$ for the number $k$ of unassigned vertices in the union.
        This yields a deterministic polynomial-time construction.

        For each pair of groups and each pair of positions consider the relation defined by adjacency at those positions.
        Each such bipartite graph is $P_9$-free by the projection argument above, since the positions have fixed auxiliary colors within each group and different groups have disjoint vertex sets.
        There are at most $t$ relations.
        Apply Lemma~\ref{lem:dense-rectangle} in a fixed order, using $\tau_i$ at step $i$ and retaining whole marked sets.
        An empty relation stays empty, and a relation of density at least $1-\tau_i$ at step $i$ has final density at least $1-\eta$ since the product of its part sizes shrinks by a factor of at most $1/\prod_{j>i}a_j^2$ thereafter.
        Moreover, in each pair of groups on different sides the marks still have density at least $1-\eta$, since each final group contains at least a $pA/2$-fraction of its family $\mathcal F$ or $\mathcal J$.
        Prescribe zero for each empty relation and one for each other relation.

        Between each pair of groups at most an $s^2\eta$-fraction of the pairs of marked sets fail to realize the prescribed matrix.
        In every group discard each set failing with more than an $\varepsilon/2$-fraction of any other group, testing all groups before the deletions.
        The fraction discarded is at most $2(q-1)s^2\eta/\varepsilon<1/2$, so the required error bound holds after deletion.
        The choice $c=\min\{\delta,\gamma,\beta pA/4\}$ covers all outcomes.
    \end{proof}

\section{Prescribing colors from the matrices}\label{sec:matrices}

    In a group of marked sets each member contributes one occurrence of the vertex at any given position.
    A vertex can occur several times in one group, but the vertex sets of distinct groups are disjoint.
    Our aim is to prescribe one color on all vertices at one position of a positive fraction of a group.

    To obtain seven vertices we work in the bipartite complement.
    The construction reserves the candidate set for the next vertex before removing possible chords.

    \begin{lemma}\label{lem:seven-groups}
        Let $X_1,\ldots,X_4,Y_1,\ldots,Y_3$ be nonempty groups of occurrences in a graph, with disjoint vertex sets for distinct groups.
        Suppose that different $X$-groups are pairwise anticomplete, as are different $Y$-groups, and that each occurrence has at most a $1/100$-fraction of nonneighbors in each group on the opposite side.
        In polynomial time one can find either subsets of some $X_i,Y_j$ whose vertex sets are complete to each other, each containing at least a tenth of the occurrences in its group, or an induced $P_7$ using one occurrence from each group and with both ends on the $X$-side.
    \end{lemma}
    \begin{proof}
        Treat each group as a set of distinct occurrences.
        Let $B$ be the bipartite graph on these occurrences in which opposite occurrences are adjacent precisely when they are nonadjacent in the given graph.
        We construct an induced path in $B$ with one vertex in each set.
        Initially take $X_1$ as the first used set and put $C_1=X_1$.
        Each unused set $Z$ has a pool $R_Z$, initially $Z$.

        At step $k$, for $1\le k\le 6$, the current candidate set $C_k$ has size at least a tenth of its original set.
        There is an unused set on the opposite side since the used sets alternate starting on the $X$-side.
        Add vertices of $C_k$ one at a time to an initially empty set $A_k$ until $|N_B(A_k)\cap R_Z|\ge |Z|/10$ for some unused opposite set $Z$.
        At the first such step the number of neighbors in each unused opposite pool is at most $11/100$ of its original set size, by the degree bound on the last added vertex.
        Choose one set $Z$ reaching the threshold, mark it used and put $C_{k+1}=N_B(A_k)\cap R_Z$.
        Remove $N_B(A_k)$ from all pools of sets still unused.
        Thus each pool loses at most $11/100$ of its original size at a step and always retains at least $34/100$ of its original size.
        If the threshold cannot be reached, take any unused opposite set $Z$.
        Then $C_k$ and $R_Z\setminus N_B(C_k)$ give the required complete subsets in the original graph, since the latter set has size at least $(34/100-1/10)|Z|$.

        After six successful steps choose $v_7\in C_7$.
        For $k=6,\ldots,1$ choose $v_k\in A_k$ adjacent in $B$ to $v_{k+1}$, which is possible by the definition of $C_{k+1}$.
        Whenever $j\ge k+2$, the set containing $v_j$ was still unused after step $k$ and its pool lost all neighbors of $A_k$.
        Hence $v_1,\ldots,v_7$ form an induced path in $B$.
        In the original graph the seven vertices induce the path $v_3,v_6,v_1,v_4,v_7,v_2,v_5$, since opposite adjacency is complemented and distinct sets on the same side are anticomplete.
        The selected vertices are distinct since they belong to distinct groups.
        Each step uses only scans of the given sets and their neighborhoods.
    \end{proof}

    A pair $(Z,a)$ with $Z\subseteq V(G)$ and $a\in\{0,1,2\}$ prescribes color $a$ on $Z$.
    We use the two ends of the path in Lemma~\ref{lem:seven-groups} at the same position in two different marked sets.
    This allows us to extend the path at both ends using a single edge of the labelled graph.

    \begin{lemma}\label{lem:dense-prescriptions}
        Fix an integer $h\ge 3$ and a rational $0<\theta\le1$.
        Let $G$ be a $P_9$-free graph in which every open neighborhood induces a bipartite graph.
        Let $\mathcal H$ be a nonempty family of $N$ sets $H$ of at most $h$ vertices such that $G[H]$ is connected and nonbipartite.
        For each $H$ let $H\subseteq A(H)\subseteq V(G)$, where every vertex of $A(H)\setminus H$ has a neighbor in $H$.
        Suppose that $A(H)$ touches $A(K)$ for at least $\theta N^2$ ordered pairs $(H,K)\in\mathcal H^2$, counting pairs with $H=K$.
        There are constants $\lambda>0$ and $b$, depending only on $h$ and $\theta$, such that in polynomial time one can find at most $b$ prescriptions covering all proper $3$-colorings of $G$.
        For each returned $(Z,a)$ the set $Z$ meets $A(H)$ for at least $\lambda N$ members $H$ of $\mathcal H$.
    \end{lemma}
    \begin{proof}
        Put $d=2(h+1)$, $s=3^d+1$, $m=2s-1$, $q=2^{d^2}$, $r=(q+1)^{mq+1}$ and $\varepsilon=1/(100m)$.
        Apply Lemma~\ref{lem:marked-families} with $r$ and $\varepsilon$, and let $c$ be its constant.
        Set $\lambda=c/10$.
        In the first outcome prescribe each of the three colors in turn on the single vertex found.
        In the second outcome write the groups as $\mathcal X_1,\ldots,\mathcal X_r$ and $\mathcal Y_1,\ldots,\mathcal Y_r$.
        Write $J_X,J_Y$ for the labelled graphs on the two sides.
        Each is connected since any external mark has a neighbor in the underlying set, and each contains a nonbipartite induced subgraph.

        For each index $i$ consider the pair of groups $\mathcal X_i,\mathcal Y_i$.
        Let $J$ be the disjoint union of $J_X$ and $J_Y$, with their positions distinguished by the side to which they belong.
        Thus $J$ records only edges within the individual marked sets.
        For $i<j$, form a matrix on the positions of $J$ by taking the four prescribed matrices from the groups of index $i$ to those of index $j$ as its four blocks.
        There are at most $q$ possible matrices since $|V(J)|\le d$.

        We select $m$ indices on which all these matrices coincide.
        Choose the least remaining index, record a most frequent matrix from it to the later indices and retain the later indices giving that matrix.
        Starting with at least $(q+1)^k$ indices leaves at least $(q+1)^{k-1}$ after one step for $k\ge1$.
        We can therefore take $mq$ steps and keep $m$ chosen indices with the same recorded matrix $M$.
        Renumber these indices in increasing order.
        The entry of $M$ from the mark of $J_X$ to the mark of $J_Y$ is one.

        In any one group, the vertices at a fixed position of at least a tenth of its marked sets meet the required number of expansions.
        Indeed, each group represents at least $cN$ distinct members of $\mathcal H$, and each marked set lies in the expansion of its underlying set.
        If we find two such vertex sets complete to each other, prescribe each color on each of them in turn.
        These six prescriptions cover all proper $3$-colorings, since two nonempty disjoint subsets of three colors cannot both have size at least two.

        All diagonal entries of $M$ are zero.
        Otherwise choose marked sets in four groups at the side of the given position on four distinct indices, successively realizing all prescribed matrices.
        This is possible since $3\varepsilon<1$, and the four vertices at that position would form a $K_4$.
        Define a graph $F$ on the positions of $J$ by joining $p$ and $u$ if $M_{pu}=1$ or $M_{up}=1$.
        Test whether there is a coloring $g$ proper on both $J$ and $F$ with $|g(N_F(p))|\le1$ for every position $p$.
        This test concerns at most $d$ positions.

        Suppose first that no such $g$ exists.
        For each odd index choose one marked set in each of its two groups so that between distinct chosen indices all four blocks of $M$ are realized.
        These choices can be made successively, since each previously selected set from another index excludes at most an $\varepsilon$-fraction of the new group and $2s\varepsilon<1$.
        No condition is imposed between the two sets of a single index.
        For each pair of odd indices $i<j$ and each position $p$, take the group of index $i+1$ on the side of $p$.
        Retain its members realizing their prescribed matrices with the four chosen sets of indices $i,j$.
        At least a $(1-4\varepsilon)$-fraction of the group remains.
        Prescribe each color in turn on the vertices at position $p$ of these members.

        To verify coverage, fix a proper $3$-coloring of $G$.
        Since $s>3^{|V(J)|}$, the pairs of sets chosen at some two odd indices $i<j$ receive the same coloring $g$ of their positions.
        The coloring is proper on $J$, and the realization of $M$ between the two indices makes it proper on $F$ as well.
        The failed test gives a position $p$ with two differently colored neighbors in $F$.
        For each such neighbor $u$, every retained vertex at position $p$ sees position $u$ of the earlier pair if $M_{up}=1$ and of the later pair if $M_{pu}=1$.
        All these retained vertices therefore receive the third color.

        Suppose now that the test succeeds.
        Then $F$ has no loops, and the colors under $g$ alternate between two distinct colors along any walk in $F$ containing an edge.
        Let $E$ be the vertex set of the component of $F$ containing the edge between the two marks.
        Since $g$ uses only two colors on $E$ and is proper on $J_X$, the nonbipartite graph $J_X$ has a position outside $E$.
        It also has a position in $E$, namely its mark.
        By connectedness there is an edge $px$ of $J_X$ with $p\in E$ and $x\notin E$.
        Choose a neighbor $u$ of $p$ in $F$.

        Take four groups at position $p$ and three at position $u$, using seven distinct indices and the side of the indicated position in each case.
        If $M_{pu}=1$, take all four indices for $p$ earlier than all three for $u$.
        Otherwise $M_{up}=1$, and we take the three indices for $u$ first.
        Since $M_{pp}=M_{uu}=0$, groups at the same position are pairwise anticomplete.
        Each occurrence misses at most an $\varepsilon$-fraction of every opposite group, where $\varepsilon\le1/100$.
        Apply Lemma~\ref{lem:seven-groups} with the four groups at $p$ as its first side.
        A complete pair gives the six prescriptions described above.
        Otherwise we obtain an induced $P_7$ with both ends at position $p$.

        In the marked set of each end add the vertex at position $x$.
        It sees that end by the edge $px$ of $J_X$.
        Since $x\notin E$ and $p,u\in E$, all entries of $M$ between $x$ and either $p$ or $u$ in both directions are zero.
        Thus neither new vertex sees any of the other six path vertices, which belong to different groups.
        The two new vertices are nonadjacent since $M_{xx}=0$.
        The nine vertices are distinct by disjointness between groups and $x\ne p$ within each end set.
        They induce a $P_9$, a contradiction.

        All group and position counts are bounded in terms of $h$ and $\theta$, so the construction takes polynomial time and $b=\max\{6,3d\binom{s}{2}\}$ suffices.
    \end{proof}

\section{The algorithm and its running time}\label{sec:algorithm}

    A prescription may meet $A(H)$ without meeting $H$.
    In this situation there is still a permanent reduction associated with an edge of $H$.
    For an edge $uv$ of the current graph write $T(uv)=N(u)\cap N(v)$.
    All vertices of a nonempty $T(uv)$ have the same color in every proper $3$-coloring, since $u,v$ must have distinct colors.
    Before deleting the domain of any prescription, extend the prescription to all of $T(uv)$ whenever it assigns a color to one of its members.
    Use the assigned color throughout $T(uv)$.
    Iterate in the current graph, discarding the prescription if two required colors disagree or a list or edge is violated.
    This takes polynomial time, since each productive step adds a vertex.
    No coloring agreeing with the original prescription is lost.
    We then perform propagation as described in Section~\ref{sec:intro}.

    For each core $H$ define $w_G(H)=1+|\{uv\in E(G[H]):T(uv)\ne\varnothing\}|$ and let $\Phi(G)=\sum_{H\in\cyc} w_G(H)$.
    Since every core has at most nine vertices, $N\le\Phi(G)\le37N$.
    In particular $\Phi(G)=O(n^9)$ on an $n$-vertex graph.

    \begin{lemma}\label{lem:decrease}
        Let $G'$ be any component remaining after extending and propagating a prescription on $G$.
        If its original domain meets the expansions of $k$ distinct cores, then $\Phi(G')\le\Phi(G)-k$.
        If $G'$ contains at most $N-k$ cores, the same inequality holds.
    \end{lemma}
    \begin{proof}
        Since $G'$ is induced, each of its cores is a core of $G$, and the weight of every surviving core is nonincreasing.
        Each core absent from $G'$ accounts for a loss of at least one, proving the second assertion.
        For the first assertion consider any core $H$ whose expansion is met and which survives in $G'$.
        A prescribed vertex of $A(H)$ now has to lie outside $H$ and belong to $T(uv)$ for some edge $uv$ of $G[H]$.
        The whole of this nonempty $T(uv)$ was prescribed and deleted.
        Thus $uv$ no longer contributes to the weight of $H$.
        Each of the $k$ cores therefore accounts for a loss of at least one, even when several use the same edge.
    \end{proof}

    \begin{proof}[Proof of Theorem~\ref{thm:main}]
        Reject an empty list or a nonbipartite neighborhood, and solve distinct connected components independently.
        An empty graph has the empty coloring.
        In a connected instance enumerate all cores and their expansions.
        If $N=0$, use Lemma~\ref{lem:core-free-terminal} followed by Lemma~\ref{thm:bip-nine}, restoring the stored colorings in the reduction.
        Otherwise use the positive constants $\alpha,\theta$ fixed in Section~\ref{sec:sparse}.
        Count the ordered pairs of cores with touching expansions, including equal pairs.
        If the count is less than $\theta N^2$, apply Lemma~\ref{lem:sparse}.
        For a prescription including the separator $S$, every component left after propagation is contained in a component of $G-S$ and hence has fewer than $N/2$ cores.
        Every other prescription meets the expansions of at least $\alpha N/32$ cores.
        If the count is at least $\theta N^2$, apply Lemma~\ref{lem:dense-prescriptions} with $h=9$ and $\mathcal H=\mathcal C$.
        All hypotheses hold by construction and the test on the open neighborhoods.
        Each of these prescriptions meets at least $\lambda N$ expansions.
        Before rejecting prescriptions that violate lists they cover all proper $3$-colorings, so after rejection they cover all $L$-colorings.
        Extend and propagate each prescription as above.
        For each surviving prescription recursively solve all remaining components.
        Accept as soon as every component for one prescription succeeds, combining the returned colorings and restoring the fixed colors.
        Reject if no prescription succeeds.

        Put $\xi=\min\{1/2,\lambda,\alpha/32\}$.
        For every recursive component $G'$, either the prescription met expansions of at least $\xi N$ cores or $G'$ contains at most $(1-\xi)N$ cores.
        By Lemma~\ref{lem:decrease} we have $\Phi(G')\le\Phi(G)-\xi N\le(1-\xi/37)\Phi(G)$.
        The depth of the recursion is therefore $O(\log(n+1))$.

        Correctness follows by induction on $\Phi(G)$.
        The case $\Phi(G)=0$ is given by the two terminal lemmas.
        Otherwise every $L$-coloring agrees with at least one of the prescriptions by their construction.
        For that prescription the coloring restricts to a solution in every recursive component.
        Conversely the colorings returned for one prescription combine because the components are pairwise anticomplete, and the list deletions ensure compatibility with all fixed colors.

        Finally, let $B$ be a fixed upper bound on the number of prescriptions at a connected instance.
        Although one prescription can leave arbitrarily many components, their vertex sets are pairwise disjoint.
        Thus the sum of the orders of all instances at depth $j$ is at most $nB^j$, starting with the initial connected components at depth zero.
        Empty components need no calls.
        Since $B$ is an absolute constant, the total number of calls is polynomial in $n$.
        Every operation in a call takes polynomial time, including the constructions with fixed rational parameters in Section~\ref{sec:exposure}.
        In particular, all parameters in the refinements are computable constants independent of $n$.
        The counts and the conditional expectations can be handled exactly with $O(1+\log(n+1))$ bits per number, since the denominators involve only fixed constants and products of a bounded number of family sizes.
        This gives the claimed deterministic polynomial-time algorithm.
    \end{proof}

\section{A limitation of the separator for longer paths}\label{sec:limit}

    The restriction $2\ell+3\ge t$ in Lemma~\ref{lem:pt-bfs} is relevant even when the sets are expansions of cores.
    The following example shows the limitation of the separator defined by counting contacts with these expansions.
    Increasing the fixed bound on the order of a core does not remove this obstruction.

    \begin{proposition}\label{prop:pt-limit}
        Fix an integer $h\ge 5$ and use the definition of a core with order bound $h$.
        For every $\eta>0$ there is a triangle-free $P_{10}$-free graph $G$ of arbitrarily large vertex connectivity with a family $\mathcal C$ of all its cores, where $N=|\mathcal C|>0$, satisfying the following conditions.
        \begin{enumerate}
            \item For every vertex $v$, at most $\eta N$ members $H\in\mathcal C$ satisfy $N_G[v]\cap A(H)\ne\varnothing$.
            \item At most $\eta N^2$ ordered pairs $(H,K)\in\mathcal C^2$ have touching expansions, counting pairs with $H=K$.
            \item All but at most $\eta N$ members of $\mathcal C$ have closed neighborhoods of size at most $\eta N$ in the graph of touching expansions.
        \end{enumerate}
    \end{proposition}
    \begin{proof}
        Let $k\ge 2$ and put $M=k^{h+2}$.
        For each $1\le i\le k$, take disjoint stable sets $B_{i,0},\ldots,B_{i,4}$ of size $M$, joining consecutive sets completely with the second indices read modulo five.
        Denote their union by $B_i$.
        For each $i$ add a stable set $X_i$ of size $k$ complete to $B_{i,0}\cup B_{i,2}$.
        Add a stable set $Z$ of size $k$ complete to all the sets $X_i$.
        There are no other edges.
        The graph is triangle-free and remains connected after deleting fewer than $k$ vertices, since each of the indicated sets retains a vertex.

        Any induced path on at least four vertices uses at most one vertex from each of the sets $B_{i,j},X_i,Z$, since two vertices in the same set have identical open neighborhoods and no two vertices of such a path have identical open neighborhoods in the path.
        An induced path avoiding $Z$ lies in some $B_i\cup X_i$ and has at most six vertices.
        An induced path on at least four vertices containing a vertex of $Z$ can continue in either direction only through some $x_i\in X_i$ and then through consecutive sets of $B_i$.
        If there is a vertex after $x_i$, its first set has index $0$ or $2$, and it cannot reach the other index since this would give a chord at $x_i$.
        The two gaps between these indices on the five-cycle have lengths two and three.
        Hence there are at most three vertices after $x_i$ in that direction, and the entire path has at most $1+2(1+3)=9$ vertices.
        Thus $G$ is $P_{10}$-free.

        Since $G$ is triangle-free, $A(H)=H$ for each core $H$.
        Moreover, every connected nonbipartite induced subgraph of order at most $h$ is a core.
        Indeed, deleting a nonempty stable set $U$ from such a subgraph leaves a component with an edge, since otherwise the subgraph would be bipartite.
        By connectedness some $a\in U$ has a neighbor $b$ in that component.
        Take a neighbor $c$ of $b$ there.
        Triangle-freeness gives $ac\notin E(G)$, as required by the core condition.

        Call a core local if it lies in some $B_i$.
        In each $B_i$ we may select $h-4$ vertices from $B_{i,0}$ and one from each of the other four sets.
        Every such selection induces a connected graph containing a five-cycle.
        Consequently $N\ge k\binom{M}{h-4}M^4$, which is at least $c_h kM^h$ for some constant $c_h>0$ and all sufficiently large $k$.
        Each nonlocal core contains a vertex of $Z\cup\bigcup_{i=1}^kX_i$ by connectedness.
        There are $n=5kM+k(k+1)$ vertices, so the number $E$ of nonlocal cores is at most $k(k+1)\sum_{j=0}^{h-1}\binom{n}{j}=O_h(k^{h+1}M^{h-1})$.
        It follows that $E/N=O_h(k^{h}/M)=O_h(k^{-2})$.

        The number of local cores in each $B_i$ is the same and is at most $N/k$.
        Every closed vertex neighborhood meets at most one $B_i$, and each local core can touch local cores only in its own $B_i$.
        Thus the number in the first assertion and the size of the closed neighborhood of any local core in the third assertion are both at most $N/k+E$.
        Counting separately ordered pairs with a nonlocal member, the total number in the second assertion is at most $N^2/k+2EN$.
        Choosing $k$ sufficiently large gives all three bounds.
    \end{proof}

    In particular, for any fixed positive contact threshold one can choose $\eta$ smaller than that threshold.
    The resulting separator is empty even before any cores are omitted, while the unique component contains all $N$ cores.
    The same example is $P_t$-free for every $t\ge 10$.
    It rules out this separator argument with the stated cores and gives no complexity lower bound for list $3$-coloring.

\section{A limitation of prescribing colors in the dense case}\label{sec:pt-obstruction}

    We show that even if almost all pairs of cores touch, no bounded number of prescriptions need both cover all proper $3$-colorings and reduce the number of cores by a fixed proportion in every component.
    The graphs in this construction are triangle-free, so all expansions equal their cores.
    As in the sparse example, the vertex connectivity can be arbitrarily large.

    \begin{proposition}\label{prop:pt-trianglefree-limit}
        Fix integers $h\ge5$, $b\ge1$ and $k\ge1$, and let $0<\eta<1$.
        With order bound $h$ on cores, there exists a $k$-connected, triangle-free, $3$-colorable $P_{10}$-free graph with $N>0$ cores such that at least $(1-\eta)N^2$ ordered pairs of cores touch.
        Give every vertex all three colors.
        In every family of at most $b$ prescriptions covering all proper $3$-colorings, some prescription survives extension and propagation and leaves a component containing more than $(1-\eta)N$ cores.
    \end{proposition}
    \begin{proof}
        Take $X=\{x_1,\ldots,x_n\}$ and $Y=\{y_1,\ldots,y_n\}$, with the matching $M=\{x_i y_i:1\le i\le n\}$.

        Fix $0<\beta<1$ to be specified below, put $m=\lceil n^{10/9}\rceil$ and choose the random sets $D_1,\ldots,D_m$ independently.
        For each $D_j$ take a uniform $b$-subset of each part, with the two choices independent.
        A target is a subset of $X$ or $Y$ of size at least $\beta n$.
        For a prescribed sequence of $b$ targets, a random set $D_j$ meets all targets with probability at least $p=(\beta/2)^b$ for large $n$.
        Indeed, sample in each part without replacement and use a different draw for each target in that part.
        At each such draw, the conditional probability of hitting its target is at least $(\beta n-b)/n\ge\beta/2$.
        If at most $n$ sets $D_j$ meet every target of a sequence, some $n$ indices contain all successful choices.
        Thus the probability of failure for some sequence is at most $2^{2bn}\binom mn(1-p)^{m-n}$, which tends to zero since $m$ grows faster than $n\log n$.

        Form the incidence graph with $X\cup Y$ on one side and a node for every $D_j$ and every edge of $M$ on the other.
        For $2\le j\le8$, a cycle of length $2j$ uses some number $r\ge1$ of random sets, since the edges of $M$ are disjoint.
        For each $r$ its expected count is at most $\binom jr m^r(2n)^r(b^2/n^2)^r$.
        To see this, choose the positions of the random sets, their distinct indices and the vertex of $X\cup Y$ immediately following each in cyclic order.
        Every step through a matching edge is then determined by its preceding vertex.
        Keep only choices with distinct vertices of $X\cup Y$ and distinct set nodes.
        Each random set must contain its two specified neighbors, independently for different sets, with probability at most $b^2/n^2$ per set.
        For two vertices in one part the probability is $b(b-1)/(n(n-1))\le b^2/n^2$, and for vertices in different parts it equals $b^2/n^2$.
        The total expectation is $O_b(n^{8/9})$.
        We may therefore choose a realization with fewer than $n$ cycles of length at most sixteen and more than $n$ successful sets for every target sequence.
        Delete a random-set node from each such cycle, retaining the entire matching.
        Fewer than $n$ random sets have been removed, so every sequence of targets is still met by at least one surviving set.

        Let $B$ consist of the matching and all edges between the two parts of each remaining $D_j$.
        No remaining $D_j$ contains both ends of a matching edge, since that would give a four-cycle in the incidence graph.
        Every cycle of length at most eight in $B$ has all its edges supplied by one set node.
        Indeed, label each edge by a node supplying it.
        If the labels are not constant, contract each cyclic run of identical labels to a single occurrence of that label and retain the vertices where the label changes.
        The resulting alternating closed walk in the incidence graph has length at most sixteen and never immediately reverses an edge, since consecutive labels differ and the transition vertices are distinct.
        Such a walk contains a cycle, a contradiction.
        Consequently $B$ has no induced six-cycle and no matching edge belongs to a cycle of length at most eight.

        Let $F$ be the bipartite complement of $B$.
        Delete both $x_i,y_i$ whenever at least one of them has degree less than $3n/4$ in $F$.
        Since $|E(B)|\le n+b^2m=o(n^2)$, at most $8|E(B)|/n=o(n)$ indices are deleted.
        Denote the remaining graph by $F'$ and the set of remaining indices by $I$.
        Its minimum degree is at least $3n/4-o(n)$, so any two vertices in the same part have a common neighbor and $F'$ is connected.
        For each $i\in I$ add a vertex $z_i$ adjacent only to $x_i,y_i$.
        The resulting graph $G_0$ is triangle-free since $x_i y_i\notin E(F')$, and it is $3$-colorable by giving $X,Y$ and the new vertices separate colors.

        Suppose there is an induced $P_{10}$ in $G_0$.
        Let $a$ be the number of its vertices in $F'$, and let $q$ and $e$ count the new vertices in its interior and at its ends, respectively.
        Then $a+q+e=10$, $e\le2$ and $2q+e\le a$ since the new vertices have disjoint neighborhoods.
        Thus $a\ge6$.
        In path order the vertices $u_1,\ldots,u_a$ in $F'$ alternate between the two parts.
        The graph they induce in $B$ is the bipartite complement of the path $u_1\cdots u_a$ with $q$ extra matching edges, one for each internal $z_i$.
        Indeed, consecutive vertices in this order are adjacent in $F'$ unless separated by a new vertex, and all nonconsecutive vertices are nonadjacent in $F'$.

        If $a\ge8$, the bipartite complement of the path induces a six-cycle in the order $u_1,u_8,u_5,u_2,u_7,u_4$.
        No extra matching edge can be a chord of this cycle, since it would lie on a cycle of length at most six.
        This contradicts the absence of induced six-cycles in $B$.
        For $a=7$ the bipartite complement is a path in the order $u_3,u_6,u_1,u_4,u_7,u_2,u_5$, and $q\ge1$.
        For $a=6$ it consists of the paths $u_3,u_6,u_1,u_4$ and $u_2,u_5$, and $q\ge2$.
        In each case adding the extra edges to this forest gives a cycle of length at most seven containing a matching edge, again a contradiction.

        Replace each vertex of $G_0$ by $k$ independent copies and each edge by all edges between the corresponding sets of copies, obtaining $G$.
        Deleting fewer than $k$ vertices leaves a copy of every original vertex, so the resulting graph is connected by connectedness of $G_0$ and the absence of isolated vertices in $G_0$.
        A proper $3$-coloring lifts by giving copies the colors of the originals.
        An induced $P_{10}$ could not use two copies of the same vertex, since those copies have identical open neighborhoods, so it would project to an induced $P_{10}$ in $G_0$.
        It is triangle-free since a triangle would project to one in $G_0$.
        Every connected nonbipartite induced subgraph of order at most $h$ is therefore a core, as in Proposition~\ref{prop:pt-limit}, and every expansion is its core.

        Write $R_i$ for the $3k$ copies of the vertices of $\{x_i,y_i,z_i\}$.
        Every core projects to a connected nonbipartite subgraph of $G_0$, since a bipartition of its image would lift to a bipartition of the core.
        An odd cycle in this image uses some $z_i$ and hence both $x_i,y_i$.
        Thus a core meets at most $h-2$ sets $R_i$.
        In particular each $R_i$ meets at most $C n^{h-3}$ cores, for a constant $C$ depending only on $h,k$, by choosing at most $h-3$ further indices and a subset of the copies at the chosen indices.

        There are at least $c n^{h-2}$ cores for some $c>0$ depending only on $h$.
        Indeed, for each $i\in I$ choose $u\in N_{F'}(x_i)$ and $v\in N_{F'}(u)\cap N_{F'}(y_i)$.
        Each choice has at least $n/3$ possibilities for large $n$ by the minimum degree bound.
        The vertices $x_i,u,v,y_i,z_i$ induce a five-cycle.
        Add any $h-5$ further neighbors of $x_i$ in $F'$ distinct from $u$ and take one fixed copy of each selected vertex.
        This gives a core, and its unique vertex projecting to some $z_i$ determines $i$, leaving at most $h^2$ possibilities for the ordered pair $u,v$ within a given core.
        This proves the bound on $N$.
        If two cores do not touch, a projected $x_i$ in the first and a projected $y_j$ in the second satisfy $x_i y_j\in E(B)$.
        Hence at most $|E(B)|C^2n^{2h-6}=o(N^2)$ ordered pairs do not touch.

        Put $\gamma=\min\{1/8,\eta c/(2C)\}$ and take $\beta=\gamma/(9k)$ in the construction.
        Choose $n$ sufficiently large for the preceding estimates, for the required density of touching pairs and for $\beta n>2b$.
        After deleting fewer than $\gamma n$ vertices of $G$, fewer than $\gamma n$ sets $R_i$ are damaged.
        On the remaining indices the root graph $F'$ still has minimum degree greater than $n/2$ and is connected.
        Each intact $R_i$ is connected, so all intact sets lie in one component.
        At most $\gamma n C n^{h-3}\le\eta N/2$ cores meet damaged sets.
        Hence this component contains more than $(1-\eta)N$ cores.

        Suppose a family as in the statement has no surviving prescription leaving such a component.
        Extend and propagate every prescription, discarding those that fail.
        In each surviving prescription include all vertices colored during propagation, with their forced colors.
        The resulting prescriptions still cover all proper $3$-colorings.
        By the previous paragraph each assigns colors to at least $\gamma n$ vertices.
        For each, at least $\beta n$ prescribed vertices agree in their color, their position $x,y$ or $z$, and their copy index.
        Take their originals as a target in $X$ or $Y$, replacing $z_i$ by $x_i$ for the third position.
        As $G$ is colorable at least one prescription survives, so we may repeat targets to obtain $b$ of them.
        Choose a surviving $D_j$ meeting every target.

        On $F'$ give color $2$ to vertices in $D_j$ and colors $0,1$ to the remaining vertices of $X,Y$, respectively.
        This coloring is proper by the definition of $B$.
        The ends of each matched pair have different colors since $D_j$ contains at most one of them.
        Give each $z_i$ the third color and lift this coloring to $G$.
        Every target contains a vertex of $D_j$ and a vertex outside $D_j$.
        For a target obtained from the $z$ position, some $x_i$ in the target lies in $D_j$, giving $z_i$ color $0$, and some other $x_{i'}$ has neither it nor its mate in $D_j$ since the target has more than $2b$ vertices.
        Then $z_{i'}$ has color $2$.
        Thus in all three positions the selected copies are not monochromatic, contradicting coverage.
    \end{proof}

    The same conclusion holds for every $t\ge10$, since the constructed graph is $P_t$-free.
    In particular, in a triangle-free graph each prescribed vertex in a core deletes the core, so the example also rules out a bounded family covering all proper colorings in which every prescription meets at least $\eta N$ expansions.
    This leaves open the use of list restrictions, other measures of progress or a family required to preserve only one solution when a solution exists.

\section*{Use of generative AI} 

    The proof presented in this paper was developed through a series of discussions with ChatGPT-6.3 (OpenAI).
    The authors take full responsibility for the content of the paper.

\section*{Concurrent work}
    Independently of our work, a recently posted preprint (https://hexagonmath.org/2612.05187v1) reports the same result.

\end{document}